%% file: main.tex
\documentclass[
  aps,
  prd,
  reprint,
  twocolumn,
  superscriptaddress,
  nofootinbib,
  amsmath,
  amssymb,
  floatfix
]{revtex4-2}

\usepackage{graphicx}
\usepackage{dcolumn}
\usepackage{bm}
\usepackage{booktabs}
\usepackage[dvipsnames]{xcolor}
\usepackage{hyperref}
\hypersetup{
  colorlinks=true,
  citecolor=MidnightBlue,
  linkcolor=BrickRed,
  urlcolor=BrickRed
}
\newif\ifhasorcidlinkpkg
\IfFileExists{orcidlink.sty}{\hasorcidlinkpkgtrue}{\hasorcidlinkpkgfalse}
\ifhasorcidlinkpkg
  \usepackage{orcidlink}
\else
  \usepackage{tikz}
  \definecolor{orcidlogocol}{HTML}{A6CE39}
  \DeclareRobustCommand{\orcidlink}[1]{%
    \texorpdfstring{%
      \href{https://orcid.org/#1}{%
        \tikz[baseline=(char.base)]{%
          \node[shape=circle,fill=orcidlogocol,inner sep=0.7pt,text=white,font=\sffamily\bfseries\fontsize{5.2}{5.2}\selectfont] (char) {iD};%
        }%
      }%
    }{}%
  }
\fi

\graphicspath{{figures/}}
\input{macros.tex}
\newcommand{\fNL}{f_{\mathrm{NL}}}
\newcommand{\sigmaFNLzero}{\sigma_{\fNL}^{(0)}}
\newcommand{\given}{\nonscript\mskip2mu\vert\nonscript\mskip2mu}

\AtBeginDocument{\thickmuskip=5mu plus 1.5mu minus 1mu\medmuskip=4mu plus 1mu minus 1mu}

\begin{document}

\title{Field-Level Non-Gaussian Inference from Gaussian Constrained Realizations: Application to the Squeezed CMB Bispectrum}

\author{Zheng Zhang\,\orcidlink{0000-0002-9154-2803}}
\email[Corresponding author: ]{zheng.zhang@manchester.ac.uk}
\affiliation{Jodrell Bank Centre for Astrophysics, University of Manchester, Manchester, M13 9PL, United Kingdom}

\author{Philip Bull\,\orcidlink{0000-0001-5668-3101}}
\affiliation{Jodrell Bank Centre for Astrophysics, University of Manchester, Manchester, M13 9PL, United Kingdom}
\affiliation{Department of Physics and Astronomy, University of the Western Cape, Cape Town 7535, South Africa}

\date{\today}

\begin{abstract}
Field-level inference can preserve information lost in summary statistics, but direct non-Gaussian sampling is costly. By contrast, Gibbs samplers efficiently generate Gaussian constrained realizations (GCRs). Where observations are masked or noisy, however, the Gaussian prior dominates, suppressing non-Gaussian couplings such as large-scale modulation of small-scale variance. We introduce a field-level importance sampling framework that reuses existing posterior draws, including GCRs, to infer non-Gaussian statistics and marginal likelihood ratios without running a new sampler. When the reference and target posteriors overlap well, direct prior-ratio reweighting suffices. When larger masks, higher noise, or stronger non-Gaussianity reduce the effective sample size, invertible field transports reshape poorly constrained modes to improve overlap, and multiple importance sampling combines the transported draws. We apply the method to the squeezed bispectrum of simulated, masked cosmic microwave background temperature maps. At $\ell_{\max}=512$, direct reweighting of $64$ existing draws costs under $20\,\mathrm{CPU\text{-}s}$, while adaptive transport and reweighting average about $440\,\mathrm{CPU\text{-}s}$ per map. The framework yields credible intervals directly from the posterior, reconstructs scale-dependent bispectra, and supports Bayesian model selection. It also jointly infers the power spectrum and bispectrum amplitude, eliminating the bias that arises when conventional cubic estimators are normalized using incorrect large-scale power.
\end{abstract}

\maketitle

\section{Introduction}
\label{sec:intro}

Cosmological parameters are routinely inferred from summary statistics compiled from heavily-processed datasets -- for example, power spectra derived from maps of the cosmic microwave background, or power spectra estimated from galaxy surveys. The summary statistics greatly reduce the dimensionality of the data, while preserving much of the cosmologically-relevant information. By additionally assuming that the summary statistics are Gaussian-distributed, and finding suitable methods for estimating their covariance matrices, a relatively simple likelihood function can be written down that makes parameter inference tractable with Markov chain Monte Carlo methods (MCMC). The use of summary statistics, and assumption of their Gaussianity, can lead to biased inferences however \cite{Carron2013, Sellentin2018, Leclercq2021}. Alternative summary statistics, including higher-order correlators, can be used to recover additional non-Gaussian information from the data \cite{Park2023}, but can also lead to biases or over-confident uncertainty estimates when fed into Gaussian likelihoods.

Field-level inference \cite{Leclercq2025} offers a way to avoid most of these issues by modelling and inferring the cosmological fields directly, producing samples -- realizations of the fields that are constrained by the data -- that can be used to map out the posterior distribution without resorting to summary statistics. This also permits the modelling of systematic and other `nuisance' effects directly within the data space, allowing the associated parameters to be naturally included in the inference too.

\begin{figure*}[t]
\centering
\includegraphics[width=\textwidth]{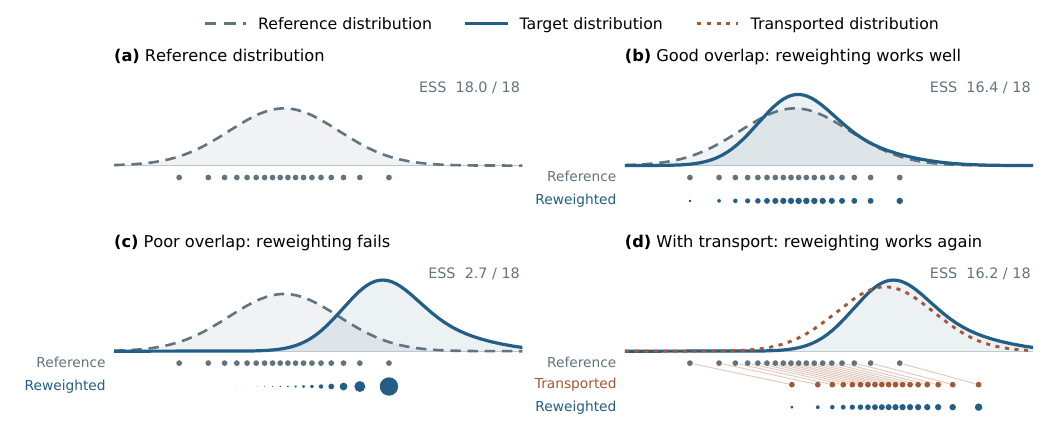}
\caption{One-dimensional schematic of importance sampling for a non-Gaussian target. (a)~All panels start with the same draws from the reference distribution. Dot area is proportional to weight. (b)~With good overlap, many draws contribute. (c)~With poor overlap, a few draws dominate and the effective sample size (ESS) falls. (d)~For the same target as in (c), transport moves the draws closer to the target (thin lines). Reweighting corrects the remaining mismatch.}
\label{fig:importance-sampling}
\end{figure*}

In likelihood-based field-level inference methods, observed cosmological maps or volumes are modelled directly through an observation likelihood and a field prior. The latent field is then inferred jointly with parameters such as the power spectrum or non-Gaussian amplitudes. Masks, beams, inhomogeneous noise, and parameter uncertainties are thus accounted for directly in the joint posterior, without relying on mock simulations to calibrate estimator covariances.
For Gaussian field priors, this approach is mature and efficient: Gibbs samplers alternate draws of samples (labelled by $i$) of the complete field $T_i$ and power spectrum $C_i$~\cite{Jewell2004,Wandelt2004, Eriksen2004, Racine2016, BeyondPlanck2023, Kennedy2023}, under a linear observation model and Gaussian noise. Each field draw is a Gaussian constrained realization (GCR), obtained with one randomized linear solve~\cite{HoffmanRibak1991,Wandelt2004}, and conditioned on other parameters (e.g. a nuisance/instrumental model). The joint posterior distribution over all of the sampled parameters is not necessarily Gaussian however; the GCR step only covers a conditionally-Gaussian subspace of the full posterior distribution, and the Gibbs sampler iterates through other (potentially non-Gaussian) subspaces too to produce each full sample.

Many cosmological signals of interest lie in (or are significantly influenced by) non-Gaussian couplings beyond the power spectrum however. Examples include cosmic microwave background (CMB) lensing~\cite{Millea2019,Millea2021}, galaxy weak lensing shear \cite{Porqueres2022}, the galaxy density field on small scales~\cite{JascheWandelt2013,Schmidt2019, Nguyen2024}, and primordial non-Gaussianity \cite{Andrews2026}. Extending field-level inference to such non-Gaussian models is far more demanding: direct approaches typically pair non-linear forward models of latent Gaussian fields with iterative Hamiltonian Monte Carlo sampling, as demonstrated on CMB and galaxy-survey simulations~\cite{ElsnerWandelt2010, Andrews2023}, requiring costly sampler runs that must be repeated for each model.

In this work, we introduce a field-level importance sampling framework that treats the posterior from an existing GCR chain as a reference distribution to infer a non-Gaussian target posterior, without running a new non-linear sampler. For any analytic or learned non-Gaussian field prior with an evaluable normalized density, direct reweighting assigns each raw GCR draw the prior ratio as its importance weight without changing the field \cite{MacKay2003}. From these weights, we obtain the marginal likelihood ratio as a function of the non-Gaussian parameters, as well as the joint posterior over those parameters, the field, and the power spectrum.

When the reference overlaps the target well, the effective sample size (ESS) stays high and direct reweighting suffices [Fig.~\ref{fig:importance-sampling}(a,b)]. However, while each raw GCR draw is constrained by the data where they are informative, its masked and noisy modes are driven by the Gaussian prior. Intuitively, under larger masks, higher noise, or stronger non-Gaussianity, only a few Gaussian draws happen to be favored by the non-Gaussian prior and receive large weights, collapsing the ESS and degrading the estimate [Fig.~\ref{fig:importance-sampling}(c)]. When overlap is poor, we apply invertible, data-aware field transformations (or ``transports'') to push those poorly constrained modes toward the target [Fig.~\ref{fig:importance-sampling}(d)], and combine multiple transports at selected parameter values (multiple importance sampling) to maintain high ESS across parameter space. We call the original draws \emph{raw GCRs} and the transformed draws \emph{transported GCRs}.

Importance sampling is already used in cosmological parameter inference to reuse MCMC chains~\cite{Christensen2001,LewisBridle2002} and estimate Bayesian evidence~\cite{Wraith2009,Kilbinger2010}. At the field level, reusing a single Gaussian Gibbs chain in weakly non-Gaussian regimes preserves the pipeline's validated instrument and noise model, allows multiple different non-Gaussian priors to be examined for only the additional cost of post-processing, and yields Bayes factors directly from the marginal-likelihood ratios (Sec.~\ref{sec:stage2-free}). Where non-Gaussianity is strong, such as on the small, non-linear scales of large-scale structure, overlap with the available Gaussian-based MCMC chains may break down, in which case direct forward-model sampling or more flexible transports are needed (Sec.~\ref{sec:discussion}).

\begin{figure*}[t]
\centering
\includegraphics[width=\textwidth]{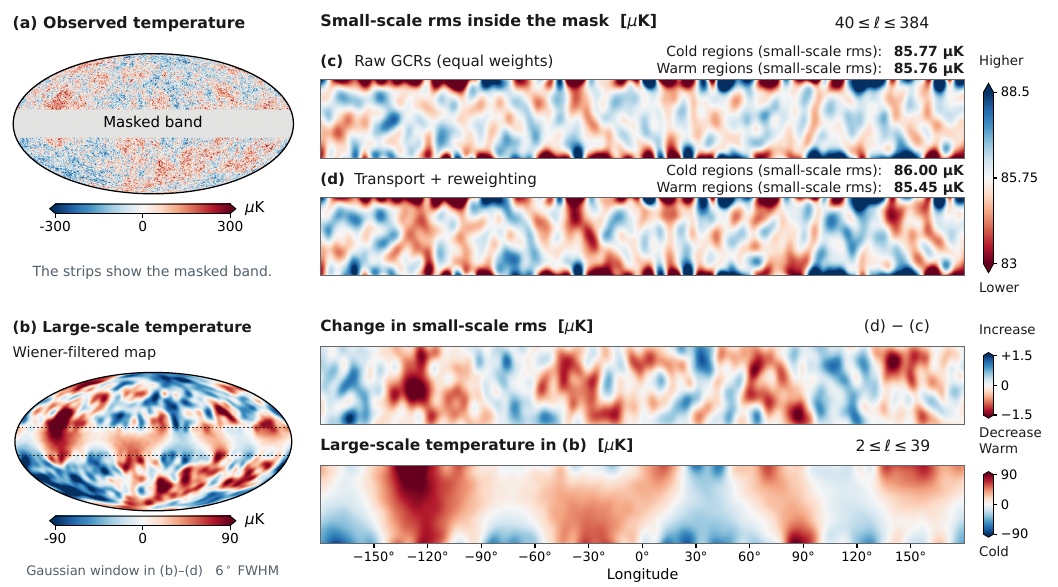}
\caption{Raw GCRs miss the coupling between large and small scales inside the mask, while transport and reweighting restore it.
(a)~Observed temperature for one simulated sky with local $\fNL^{\mathrm{true}}=100$.
(b)~The Wiener-filtered large-scale temperature. Its sign defines cold and warm regions. (c)~For equally weighted raw GCRs of this map, the small-scale root mean square (rms) is nearly the same in both regions. (d)~We transport the same draws [Eq.~\eqref{eq:path-a-map}] and reweight them at $\fNL=+100$. The rms is now about $0.6\,\mu\mathrm{K}$ higher in cold regions, as expected for this model.}
\label{fig:mechanism}
\end{figure*}

We demonstrate the framework on the squeezed CMB temperature bispectrum, a natural weakly non-Gaussian target whose amplitude and shape distinguish between models of inflation~\cite{Planck2018NG}. For the local primordial amplitude $\fNL$, squeezed triangles carry about $90\%$ of the full-sky Fisher information at the resolutions studied here (Sec.~\ref{sec:field-law}). Because the leading long--short--short coupling is quadratic in the short modes at fixed long modes, we encode the large-scale modulation of small-scale power in a conditional Gaussian covariance and obtain an analytically normalized non-Gaussian field prior.

In practice, measuring the CMB bispectrum requires handling Galactic masks, inhomogeneous noise, and an imperfectly known power spectrum. Standard CMB bispectrum analyses use optimal (minimum-variance) cubic estimators derived in the weak-non-Gaussianity limit, normalized with a fixed fiducial power spectrum. Template (such as KSW) and binned estimators, as used in Planck analyses, typically handle masks with diffusive inpainting and a linear correction~\cite{KSW2005, Bucher2010, SmithZaldarriaga2011, Bucher2016, Gruetjen2017, Planck2018NG}. Mask-free binned estimators for higher-order spectra on the sphere (such as \texttt{PolyBin}~\cite{Philcox2023}) instead avoid diffusive inpainting by using linear (ideally inverse-covariance) weighting and Monte Carlo Fisher deconvolution. Both approaches remain fixed-spectrum point estimators, whose uncertainties in the presence of non-Gaussianity require mock calibration. In comparison, likelihood-based field-level inference targets the full posterior under a non-Gaussian field prior.

Outside of masked regions, raw GCR field samples can follow the `true' field (up to the noise level), and so can reliably recover non-Gaussian features. A raw GCR fills the masked region in Fig.~\ref{fig:mechanism}(a) with Gaussian fluctuations conditioned on the measured map however~\cite{BucherLouis2012,Kim2012}. Simply averaging a full-sky-normalized squeezed cubic estimator over these equally weighted draws therefore dilutes the signal because the prior-driven modes carry little non-Gaussianity.

In likelihood-based field-level inference, all constraining information comes from the observed sky, yet whenever the prior is defined in full-sky modes (such as spherical harmonics), obtaining the parameter posterior implicitly marginalizes over the masked and noisy modes. When this marginalization is carried out by reweighting GCR draws, the masked region serves as a direct probe of poorly constrained modes. Inside it, raw GCRs at fixed power spectrum have the same short-mode conditional covariance for every long-mode background -- i.e. the expected `position-dependence' of the power spectrum does not emerge. This misses the squeezed-bispectrum modulation of small-scale variance that dominates the three-point signal of local $\fNL$. Equally weighted raw GCRs thus give nearly the same small-scale rms in cold and warm regions of the mask [Fig.~\ref{fig:mechanism}(b,c)]. Field transport and reweighting recover the expected increase in small-scale rms in cold regions [Fig.~\ref{fig:mechanism}(d)], suppressing the Monte Carlo variance of the marginalization rather than introducing artificial signal.

In the rest of this paper, we develop the general reweighting and field-transport formalism and specialize it to squeezed CMB bispectra in Sec.~\ref{sec:formalism}. In Sec.~\ref{sec:results}, we demonstrate the key capabilities of the framework on simulated masked CMB skies, first testing when direct reweighting suffices, benchmarking the marginal likelihood for local $\fNL$ against direct field-level MCMC, and testing local-$\fNL$ recovery and uncertainty calibration against the KSW estimator (Sec.~\ref{sec:cert}). We then jointly infer the power spectrum and $\fNL$ (Sec.~\ref{sec:stage3-joint}) before reconstructing scale-dependent squeezed bispectra with Bayes factor model comparison (Sec.~\ref{sec:stage2-free}). Finally, we discuss scope and extensions in Sec.~\ref{sec:discussion}, with implementation details and matrix-free asymmetric-mask tests in Appendices~\ref{app:impl} and~\ref{app:asym}.

\section{Formalism}
\label{sec:formalism}

We first develop the general reweighting and field-transport formalism for an arbitrary normalized non-Gaussian prior. Section~\ref{sec:field-law} then specializes it to squeezed CMB bispectra, where long-wavelength modes modulate small-scale variance.

\subsection{General framework: reweighting and transport}
\label{sec:general-framework}

Consider $N$ draws $(T_i, C_i)$ from the reference posterior
\begin{equation}
p_0(T, C \given d) = \frac{p(d \given T)\, p_0(T \given C)\, p(C)}{p_0(d)},
\label{eq:ref-posterior}
\end{equation}
built from the observation likelihood $p(d \given T)$, reference field prior $p_0(T \given C)$,\footnote{For GCRs, $p_0(T \given C)$ is Gaussian.}   power spectrum prior $p(C)$, and evidence $p_0(d)$.
To infer general non-Gaussian parameters $\theta$ under the same observation model and power spectrum prior, we replace the reference field prior by any normalized non-Gaussian prior $p(T \given C, \theta)$ (recovering $p_0$ at $\theta = 0$). Bayes' rule then yields the marginal likelihood ratio
\begin{equation}
Z(\theta) \equiv \frac{p(d \given \theta)}{p_0(d)}
= \int w(T, C; \theta)\, p_0(T, C \given d)\, dT\, dC,
\label{eq:reweight-identity}
\end{equation}
where $w(T, C; \theta) \equiv p(T \given C, \theta)/p_0(T \given C)$ is the prior-ratio importance weight. Approximating Eq.~\eqref{eq:reweight-identity} with the $N$ draws gives the Monte Carlo estimator $\hat Z(\theta)$ and the estimated marginal posterior,
\begin{equation}
\hat Z(\theta) = \frac{1}{N}\sum_{i=1}^{N} w(T_i, C_i; \theta),
\quad
\hat p(\theta \given d) \propto p(\theta)\,\hat Z(\theta).
\label{eq:direct-estimator}
\end{equation}
For exact draws and weights, Eq.~\eqref{eq:direct-estimator} gives an unbiased fixed-$N$ estimate $\hat Z(\theta)$ of the marginal likelihood ratio. Normalizing $p(\theta)\,\hat Z(\theta)$ then yields the estimated marginal posterior $\hat p(\theta \given d)$. At fixed $\theta$, weighting the draws $(T_i, C_i)$ by $w$ estimates the conditional field-and-spectrum posterior $p(T, C \given d, \theta)$. Multiplying by $\hat p(\theta\given d)$ gives our estimate of the full joint posterior $p(T, C, \theta \given d)$.

Direct reweighting [Eq.~\eqref{eq:direct-estimator}] fails when a few draws dominate the weights. We diagnose this with the effective sample size,
\begin{equation}
\mathrm{ESS} = \frac{\left(\sum_{i=1}^{N} w_i \right )^2}{\sum_{i=1}^{N} w_i^2}.
\end{equation}
For small $|\theta|$, the ESS decays exponentially with the conditional variance of the log-weights $\sigma_{\log w}^2(\theta)$:
\begin{equation}
\frac{\mathrm{ESS}}{N}
\approx e^{-\sigma_{\log w}^2(\theta)},
\qquad
\sigma_{\log w}^2(\theta)
\simeq \theta^2 \operatorname{Var}_0(X \given d),
\label{eq:ess-law}
\end{equation}
at leading order for scalar $\theta$ at fixed $C$.\footnote{Replacing $\theta^2\operatorname{Var}_0(X\given d)$ with $\theta^{\mathsf{T}}\operatorname{Cov}_0(X\given d)\theta$ for vector $\theta$.} Here, $\operatorname{Var}_0$ is under $p_0(T\given C,d)$ and $X = \partial_\theta \log p(T \given C, \theta)\big|_{\theta=0}$ is the log-prior score.

% On one sky $d$, $\sigma_{\log w}^2$ is set by $\operatorname{Var}_0(X \given d)$; averaging over $d\sim p_0$ gives the missing Fisher information $\mathbb{E}_{d\sim p_0}[\operatorname{Var}_0(X \given d)] = \mathcal{I} - \mathcal{I}_{\mathrm{eff}}$~\cite{OrchardWoodbury1972,Louis1982}, where $\mathcal{I} = \operatorname{Var}_0(X)$ is the full-sky Fisher information and $\mathcal{I}_{\mathrm{eff}}$ the retained information ($\mathcal{I}_{\mathrm{eff}} \approx f_{\mathrm{sky}}\,\mathcal{I}$ at high signal-to-noise ratio, where $f_{\mathrm{sky}}$ is the observed sky fraction).

Well-measured modes barely vary across draws and add little to $\operatorname{Var}_0(X \given d)$. Its ensemble average equals the Fisher information lost to masking and noise~\cite{OrchardWoodbury1972, Louis1982} -- roughly the full sky Fisher information multiplied by the masked fraction at high signal-noise ratio.
Thus, the reference and target posteriors overlap well ($\sigma_{\log w}^2 \ll 1$) whenever little non-Gaussian information is hidden in masked or noisy modes (either because the masked or noisy fraction is small or because the non-Gaussianity is modest). When stronger non-Gaussianity combines with larger masks or higher noise, however, the weights vary widely across draws ($\sigma_{\log w}^2 \gtrsim 1$) or become dominated by rare extreme draws (breaking Eq.~\eqref{eq:ess-law}), collapsing the ESS.
% Transport can then improve overlap [Fig.~\ref{fig:importance-sampling}(c,d)].

To recover high ESS, we push the reference draws closer to the target posterior with an invertible, data-aware field transformation $\tilde{T} = \mathcal{T}(T; C, d)$ (hereafter a \emph{transport}) that leaves well-measured modes nearly fixed while reshaping masked or noisy ones. In Fig.~\ref{fig:importance-sampling}(d), \mbox{$\tilde x=0.89x+1.65$} shifts and slightly narrows the reference distribution. Reweighting corrects the remaining mismatch.

Transporting each draw $(T_i, C_i) \sim p_0(T, C \given d)$ to $(\tilde{T}_i, C_i)$ while keeping equal weights $1/N$ conserves probability mass ($q\,d\tilde{T}\,dC = p_0\,dT\,dC$), so the equally weighted transported draws represent the density $q(\tilde{T}, C \given d) = p_0(T, C \given d)\,|J_{\mathcal{T}}|^{-1}$, where $J_{\mathcal{T}} = \det(\partial\tilde{T}/\partial T)$ (since the transport does not change $C$). Rewriting the marginal likelihood ratio in Eq.~\eqref{eq:reweight-identity} as an expectation over $q(\tilde{T}, C \given d)$ gives
\begin{equation}
Z(\theta)
= \int w_{\mathcal{T}}(\tilde{T}, C; \theta)\, q(\tilde{T}, C \given d)\, d\tilde{T}\, dC,
\label{eq:transport-identity}
\end{equation}
where the transported importance weight is defined as
\begin{equation}
\begin{aligned}
w_{\mathcal{T}}(\tilde{T}, C; \theta)
&\equiv w(\tilde{T}, C; \theta)\,\frac{p_0(\tilde{T}, C \given d)}{q(\tilde{T}, C \given d)} \\
&= \frac{p(d \given \tilde{T})\,p(\tilde{T} \given C, \theta)}{p(d \given T)\,p_0(T \given C)}\,|J_{\mathcal{T}}|.
\end{aligned}
\label{eq:transport-weight}
\end{equation}
The second equality eliminates the unknown posterior normalization to give the explicit expression evaluated in practice from likelihood, prior, and Jacobian factors. Hence, averaging $w_{\mathcal{T}}(\tilde{T}_i, C_i; \theta)$ equally over the $N$ transformed draws estimates $Z(\theta)$. Meanwhile, because Eq.~\eqref{eq:transport-identity} and the first equality of Eq.~\eqref{eq:transport-weight} simply reweight from $q$ back to $p_0$, they hold for any strictly positive density $q(\tilde{T}, C \given d)$.

A single transport only covers the posterior around one parameter value. To cover a broader range of $\theta$, we apply multiple transports targeting different reference values (hereafter \emph{anchors}) to every draw. This produces a transformed field $\tilde{T}_{i,a}$ with density $q_a$ for each anchor $a = 1, \dots, A$. Combining all of these equally weighted draws gives an effective density $\bar{q}$ equal to the average of the individual $q_a$. 

Replacing $q$ with $\bar{q}$ in Eqs.~\eqref{eq:transport-identity}--\eqref{eq:transport-weight} defines the importance weights for draws obtained from multiple transports. This approach is known as multiple importance sampling (MIS)~\cite{VeachGuibas1995}. The estimated marginal likelihood ratio is then given by
\begin{equation}
\hat{Z}(\theta)
= \frac{1}{N \cdot A}\sum_{i=1}^{N}\sum_{a=1}^{A}
\frac{w(\tilde{T}_{i,a}, C_i; \theta)\,p_0(\tilde{T}_{i,a}, C_i \given d)}
{\bar{q}(\tilde{T}_{i,a}, C_i \given d)},
\label{eq:mis-weight}
\end{equation}
where each $q_b$ is evaluated via $\mathcal{T}_b^{-1}$ and its Jacobian (reducing to Eqs.~\eqref{eq:transport-identity}--\eqref{eq:transport-weight} for $A = 1$). Summing all $q_b$ keeps the denominator from becoming small wherever any anchor covers a region, avoiding variance blowup from mismatched anchors. Summing the $A$ candidate weights per base draw $T_i$ before evaluating the ESS defines the \emph{base-draw ESS} ($\in [1, N]$, fraction $\mathrm{ESS}/N$). We use this ESS unless stated otherwise. For exact draws, densities and weights, Eq.~\eqref{eq:mis-weight} is unbiased for $Z(\theta)$ at fixed $N$ and anchors. Beyond fixed-anchor MIS, the framework admits other strategies, e.g., conditioned transports~\cite{ElMoselhyMarzouk2012} or annealed importance sampling~\cite{Neal2001}.

\subsection{Application to the squeezed bispectrum}
\label{sec:field-law}

We apply Sec.~\ref{sec:general-framework} to squeezed CMB bispectra, where long-wavelength modes modulate small-scale power. Physically, they are a primary cosmological target, probing local and multi-field inflation and secondary effects like integrated Sachs--Wolfe--lensing~\cite{Planck2018NG}. Structurally, at fixed long modes a long--short--short coupling is only quadratic in the short modes, allowing us to keep their conditional distribution Gaussian and construct a positive, normalized prior [Eq.~\eqref{eq:sl-law}] and a closed-form field transport [Eq.~\eqref{eq:path-a-map}]. This avoids the breakdown of general perturbative priors (for example, Edgeworth expansions turn negative in the tails and cubic terms in $\log p$ diverge).

\begin{figure*}[t]
\centering
\includegraphics[width=\textwidth]{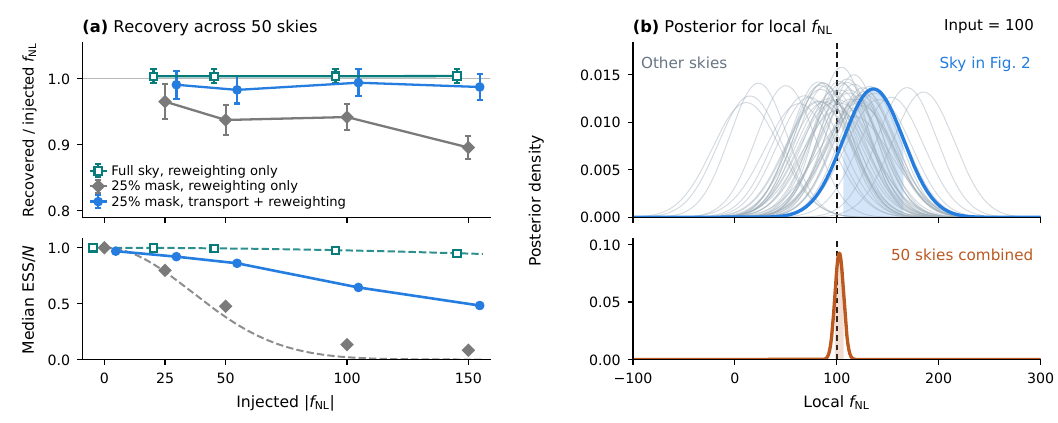}
\caption{Recovery of local $\fNL$. (a)~Across skies, we show the average ratio of posterior mean to input, with one standard error (top), and the median $\mathrm{ESS}/N$ at the input (bottom). Dashed curves give the prediction for reweighting alone [Eq.~\eqref{eq:ess-law}]. (b)~Posteriors after transport and reweighting with a $25\%$ mask and input $\fNL=+100$ (dashed line). The upper panel shows the single-sky posteriors (blue for the sky in Fig.~\ref{fig:mechanism}, grey for the others). 
The lower panel shows the joint posterior (orange), obtained by multiplying the single-sky likelihoods and applying the prior once. 
The scatter of the single-sky posterior means mainly reflects cosmic variance and decreases with greater sky coverage or higher $\ell_{\max}$. Shading marks central $68\%$ intervals.}
\label{fig:diagnosis-cert}
\end{figure*}

\paragraph{Squeezed-bispectrum prior.} We whiten the real harmonic modes, $z_{\ell m} = T_{\ell m}/\sqrt{C_\ell}$ (giving $p_0$ unit variance), and split them into long ($L$, $2 \le \ell \le \ell_{\mathrm{cut}}$) and short ($S$, $\ell_{\mathrm{cut}} < \ell \le \ell_{\max}$) modes. We model the squeezed bispectrum as long-mode modulation of small-scale power (the cosmologically relevant mechanism), keeping $L$ Gaussian and modulating the conditional covariance of $S$ exponentially to guarantee positive definiteness for all $L$:
\begin{equation}
L \sim \mathcal{N}(0, I_L),
\qquad
S \given L, \mathbf{a} \sim \mathcal{N}\!\big(0, \exp[K(L; \mathbf{a})]\big),
\label{eq:sl-law}
\end{equation}
where $I_L$ is the long-mode identity matrix and the modulation kernel $K(L; \mathbf{a}) = \sum_{q=1}^p a_q K_q(L)$ sums over $p$ squeezed triangle bins $q = (\alpha, j, k)$ (long band $\alpha$, short bands $j, k$) with free amplitude parameters $a_q$ and fixed basis operators $K_q(L)$. Physically, $K_q(L)$ locally modulates short-mode maps in bands $(j, k)$ by the band-$\alpha$ long-mode map in pixel space, matching the standard binned-bispectrum coupling~\cite{Bucher2010,Bucher2016} (Appendix~\ref{app:impl}). Because the long-mode map is linear in $L$ and has zero sky mean (for $\ell \ge 2$), each $K_q(L)$ is linear in $L$ and traceless ($\operatorname{tr} K_q = 0$, so $\det\exp K \equiv 1$), leaving Eq.~\eqref{eq:sl-law} automatically normalized. Expanding $\exp[K] = I_S + \sum_q a_q K_q(L) + \cdots$ (with short-mode identity matrix $I_S$) shows that each $a_q$ directly sets the squeezed bispectrum amplitude in triangle bin $q$. Because even powers of Gaussian $L$ do not contribute to the three-point function, higher-order corrections start only at $O(K^3)$, which is small for weak per-mode modulation ($\|K\| \ll 1$). Leaving $\mathbf{a}$ free therefore reconstructs scale-dependent squeezed shapes.

Taking the log ratio of Eq.~\eqref{eq:sl-law} to $p_0$ [Eq.~\eqref{eq:reweight-identity}] gives the exact log-weight,
\begin{equation}
\log w(L, S; \mathbf{a})
= \frac{1}{2} S^{\mathsf{T}} \big[I_S - \exp\!\big(-K(L; \mathbf{a})\big)\big] S,
\label{eq:exact-logw}
\end{equation}
whose expansion in $K$ recovers the tree-level cubic bispectrum statistic $\frac{1}{2} S^{\mathsf{T}} K S$ at first order and a second-order variance-modulation term $-\frac{1}{4} S^{\mathsf{T}} K^2 S$. In importance sampling, if a target Gaussian is wider than the proposal, the weight variance diverges once the target variance reaches twice the proposal variance. For masked (unobserved) short modes, where the data add no constraint, this occurs whenever the largest eigenvalue of $K$ reaches $\log 2$ (where $\exp[K]$ doubles the unit Gaussian variance, whereas well-measured modes are constrained by the data and remain finite). Because Gaussian $L$ is unbounded, the formal weight variance diverges for any $\mathbf{a} \ne 0$ when masked modes are present. At modest $|\mathbf{a}|$, crossing $\log 2$ lies far in the Gaussian tail and is negligible at finite $N$, whereas at larger amplitudes rare extreme $L$ draws approach or cross this threshold even when typical skies sit below it, reinforcing the need for field transport.

\paragraph{Local CMB model and \texorpdfstring{$C_\ell$}{C\_ell} scaling.} A primordial potential $\Phi + \fNL\Phi^2$ projects onto $T = G + \fNL Q$, with Gaussian $G$, quadratic $Q$, and amplitude $\fNL$~\cite{Planck2018NG}. Setting $\mathbf{a} = \fNL\,\mathbf{a}_{\mathrm{loc}}$ (unit-$\fNL$ local template $\mathbf{a}_{\mathrm{loc}}$) reduces $K(L; \mathbf{a})$ to $\fNL\,K(L)$ for one-parameter $\fNL$ inference. Because local non-Gaussianity peaks in squeezed triangles, long--short--short bins with $\ell_{\mathrm{cut}} = 39$ (four long bands) capture $88.9\%$ ($90.2\%$) of the full binned local-$\fNL$ Fisher information at $\ell_{\max}=384$ ($512$). When $C_\ell$ is also unknown, we scale a Gaussian reference spectrum $C_{\ell,*}$ by bandpower factors $c = \{c_b\}$ ($C_\ell = c_b C_{\ell,*}$ for $\ell$ in band $b$). Reweighting Gibbs draws then jointly infers $c$ and $\fNL$ (or free binned amplitudes $\mathbf{a}$, plus the map $T$ if desired). For the local model, varying $C_\ell$ shifts both the bispectrum and whitening scale $\sqrt{C_\ell}$. Rather than recomputing 3D transfer integrals per draw, we compute a reference kernel $K_*(L)$ once at $C_{\ell,*}$ and rescale each $(\alpha, j, k)$ block analytically. In the squeezed limit ($\ell_1 \ll \ell_2, \ell_3$), the local bispectrum scales as $\fNL C_{\ell_1}(C_{\ell_2} + C_{\ell_3})$, so whitening by $\sqrt{C_{\ell_1} C_{\ell_2} C_{\ell_3}}$ relative to $C_{\ell,*}$ multiplies each $(\alpha, j, k)$ block by

\begin{figure*}[t]
\centering
\includegraphics[width=\textwidth]{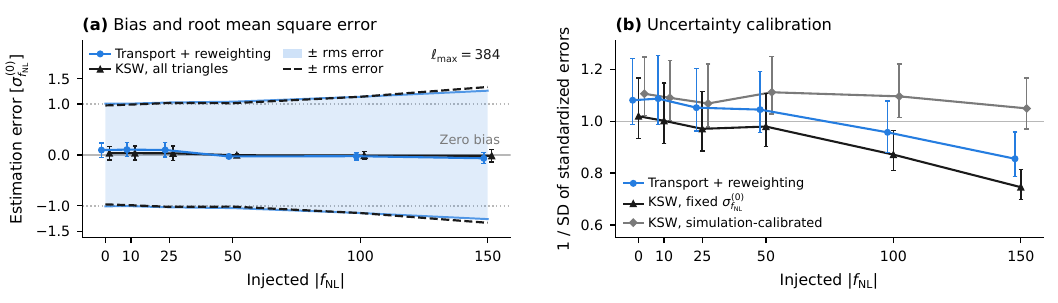}
\caption{With $C_\ell$ fixed to its true value, transport and reweighting achieve similar precision to KSW. Our posterior uncertainties agree with the scatter across skies up to $|\fNL^{\mathrm{true}}|=100$, without calibration on simulations.
(a)~Mean bias (points) and single-sky rms error (band and dashed lines). For the bias alone, we reverse the sign of errors for negative inputs.
(b)~Agreement between reported uncertainties and actual scatter. Unity indicates correct calibration, and values below unity indicate underestimated uncertainties. Error bars show $68\%$ intervals from resampling skies.}
\label{fig:template-fnl}
\end{figure*}

\begin{equation}
r_{\alpha, j, k}(c) = \sqrt{c_\alpha}\,\frac{c_j \bar{C}_{j,*} + c_k \bar{C}_{k,*}}{\sqrt{c_j c_k}\,(\bar{C}_{j,*} + \bar{C}_{k,*})},
\label{eq:kphys}
\end{equation}
where $\bar{C}_{b,*}$ is the band-$b$ mean of $C_{\ell,*}$, yielding the physically rescaled kernel $K_{\mathrm{phys}}(L; c)$. For $j=k$, $\bar{C}_{j,*}$ cancels and $r_{\alpha, j, k}(c)$ reduces to $\sqrt{c_\alpha}$ (long-mode amplitude scaling), while scalar block rescaling keeps $K_{\mathrm{phys}}(L; c)$ traceless and Eq.~\eqref{eq:sl-law} normalized for all $c$.

\paragraph{Field transport.} At fixed $C$, the short modes in raw GCRs follow the posterior $p_0(S \given L, d)$ (mean $\mu$, covariance $\Sigma$), leaving masked and noisy short modes without Eq.~\eqref{eq:sl-law}'s $L$-modulation.
We combine multiple transports so that the same set of field samples can be efficiently reweighted for a range of bispectrum amplitudes and shapes. For the local model, we choose different values of $\fNL$ as anchors [Eqs.~\eqref{eq:transport-identity}--\eqref{eq:mis-weight}].
Less abstractly, we hold $L$ fixed and construct transports $\mathcal{T}_a$ pushing these draws toward $p(S \given L, d, f_a)$ at anchors $\fNL=f_a$, keeping well-measured modes nearly unchanged while modulating prior-driven modes. This selective scaling is realized by weighting $K(L)$ with $\Sigma$, since $\Sigma \ll I_S$ where data constrain the sky. Splitting $S = \mu + \epsilon$ defines $\mathcal{T}_a$ via $(L, S) \mapsto (L, S_a)$,
\begin{equation}
S_a = \big(\mu + f_a \Sigma K(L) \mu\big) + W(L; f_a)\,\epsilon,
\label{eq:path-a-map}
\end{equation}
where $W(L; f_a) = \exp\!\big(\frac{1}{2} f_a \Sigma K(L)\big)$.\footnote{Replacing $f_a K$ by $K(L; \mathbf{a})$ for multi-parameter anchors} The transported temperature is $\tilde T_{\ell m}=\sqrt{C_\ell}\,\tilde z_{\ell m}$ with $\tilde z=(L,S_a)$. For Fig.~\ref{fig:mechanism}(d), we keep $L$ fixed in each draw from (c), apply Eq.~\eqref{eq:path-a-map} at $f_a=+100$ and reweight. Under this transport, unconstrained short modes ($\Sigma = I_S$) acquire the exact covariance $\exp(f_a K)$ and partially observed modes match $p(S \given L, d, f_a)$ to leading order in $f_a K$. This helps explain the gentler ESS decay at large $|\fNL|$ [Fig.~\ref{fig:diagnosis-cert}(a)].

Each anchor defines the proposal density $q_a(\tilde{T}, C \given d) = p_0(\mathcal{T}_a^{-1}(\tilde{T}), C \given d)\,|J_{\mathcal{T}_a}|^{-1}$ in Eqs.~\eqref{eq:transport-identity}--\eqref{eq:mis-weight}. Fixed $L$ and matrix-exponential $W$ invert $\mathcal{T}_a$ via $W^{-1}(L; f_a) = W(L; -f_a)$ and reduce $|J_{\mathcal{T}_a}| = |\det W(L; f_a)|$ to an exact trace,
\begin{equation}
\log|\det W(L; f_a)| = \frac{f_a}{2}\operatorname{tr}\!\big(\Sigma K(L)\big) = \frac{f_a}{2} g^{\mathsf{T}} L,
\label{eq:path-a-jac}
\end{equation}
where $g$ depends only on mask, noise, and $C_\ell$ (as $K$ is linear in $L$) and is precomputed once. We describe the numerical approximations in Appendix~\ref{app:impl}.

\section{Demonstration on CMB Skies}
\label{sec:results}

We need many independent simulated skies to measure the bias in $\fNL$ and compare our error bars with the scatter across skies. We therefore use $\ell_{\max}=384$ for most tests. This keeps the cost per sky low while giving an expected signal of $3.6\sigmaFNLzero$ for $\fNL=100$. Here $\sigmaFNLzero=\CalLowFullSigmaZero$ is the expected uncertainty on $\fNL$ from a single masked sky at zero signal, using KSW (Appendix~\ref{app:impl}). We repeat selected tests at $\ell_{\max}=512$ to check whether our estimates and uncertainties remain accurate at higher sensitivity.

Baseline skies are local simulations $T = G + \fNL^{\mathrm{true}} Q$ projected from 3D primordial potentials via \texttt{CAMB} transfer functions~\cite{Lewis2000,ElsnerWandelt2009}. We use a $10'$ beam, inhomogeneous noise with a nominal level of $40\,\mu\mathrm{K\,arcmin}$ and a Galactic mask covering $25\%$ of the sky ($|b|<14.5^\circ$). The symmetry of this mask lets us solve independently for each $m$. We test a more general mask in Appendix~\ref{app:asym}. 

Unless otherwise stated, we simulate $50$ independent \emph{skies} for each set of input parameters and fix $C_\ell$ to its input value. For each observed map, we start with $50$ \emph{draws} from the reference posterior. Each draw includes the full-sky temperature field and, in the joint fit of Sec.~\ref{sec:stage3-joint}, the power spectrum. We count each draw only once, even if we transport it several times.

\begin{figure*}[t]
\centering
\includegraphics[width=\textwidth]{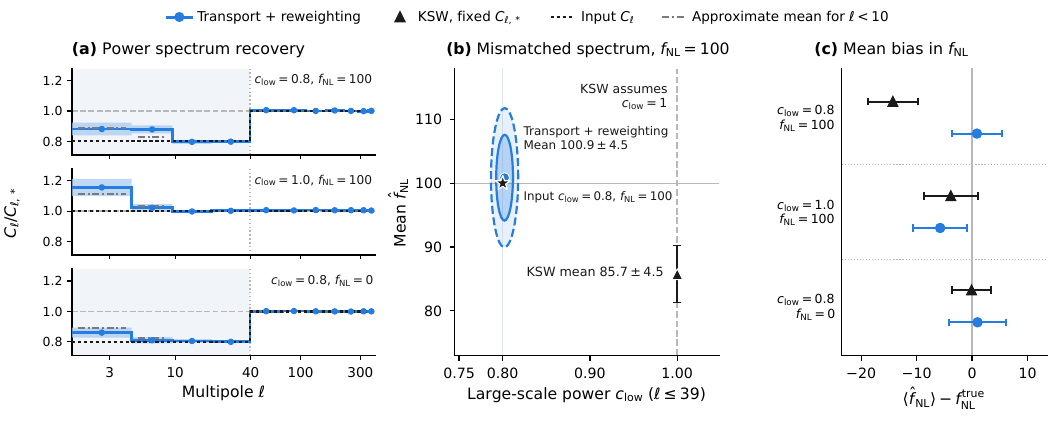}
\caption{Joint inference with transport and reweighting recovers both the power spectrum and local $\fNL$. The conventional KSW estimator, by contrast, underestimates $\fNL$ when the assumed large-scale power is too high. We average the single-sky estimates for each input. KSW assumes the fiducial spectrum $C_{\ell,*}$.
(a)~Mean recovered power relative to $C_{\ell,*}$. The input ratio is $c_{\mathrm{low}}$ at $\ell\le39$ and one above. Shading marks reduced input power. Grey dash-dotted lines show the expected posterior means in the two lowest bands.
(b)~The star marks the input. The ellipses show the $68\%$ and $95\%$ confidence regions for the mean estimates across skies.
(c)~Mean estimate minus input $\fNL$. Blue bands in (a) and bars in (b,c) show one standard error of the mean.}
\label{fig:joint-power}
\end{figure*}

\subsection{Field transport, MCMC benchmark, and calibration}
\label{sec:cert}

\paragraph{When does transport help?} We first test the ESS decay law [Eq.~\eqref{eq:ess-law}] to see when direct reweighting works and when transport is needed [Fig.~\ref{fig:diagnosis-cert}(a)]. We analyze each noisy map with and without the mask. For each masked map, both methods use the same draws. For each sky, we average the recovery ratio and ESS fraction over positive and negative injections of the same $|\fNL|$. This reduces scatter from cosmic variance and noise. Without a mask, direct reweighting remains highly effective even for strong signals ($|\fNL^{\mathrm{true}}|=150$), retaining nearly full efficiency (median $\mathrm{ESS}/N = \RegOneFullHiESSOneFiftyPct\%$). With the $25\%$ mask, the median falls to $\RegOneMaskStrongESSOneFiftyPct\%$ at the same amplitude. Here, the variance of the weights tends to depress $\log\hat Z$ at large $|\fNL|$ and pull peaks toward zero. Transport with three anchors chosen from the data raises the median $\mathrm{ESS}/N$ to $\RegOneMaskStrongMISESSOneFiftyPct\%$ and the ratio of recovered to input $\fNL$ from $\RegOneMaskStrongRatioOneFifty\pm\RegOneMaskStrongRatioOneFiftySE$ to $\RegOneMaskStrongPARatioOneFifty\pm\RegOneMaskStrongPARatioOneFiftySE$. With good overlap, direct reweighting of $64$ draws at $\ell_{\max}=512$ takes $\RegOneDirectSixtyFourCPUS\,\mathrm{CPU\text{-}s}$ ($\RegOneDirectWithGCRSixtyFourCPUS\,\mathrm{CPU\text{-}s}$ including the draws).

Observing more of the sky or increasing $\ell_{\max}$ lets us average the measured coupling between large and small scales over more modes. For the skies in Fig.~\ref{fig:diagnosis-cert}(b), the standard deviation of the posterior means falls from $33.5$ at $\ell_{\max}=384$ to $27.9$ at $512$. 
% For the joint posterior we multiply the single-sky likelihoods and apply the flat prior once.

\paragraph{MCMC benchmark.} We compare transport and reweighting with MCMC on two masked skies at $\fNL^{\mathrm{true}}=+100$ and $\ell_{\max}=512$ (Table~\ref{tab:perf}). With five fixed anchors, we use about a quarter of the MCMC CPU time. Near the peak, the largest difference in $\log Z$ is $\RThreeFamHighMaxDelta$. In a separate timing test with three adaptive anchors, the average CPU cost per map is about $1/\BenchSpeedupHigh$ of the MCMC cost, equivalent to $\fpeval{round(\BenchHighWall,0)}$ seconds on $20$ fully utilized cores.

\begin{figure*}[t]
\centering
\includegraphics[width=\textwidth]{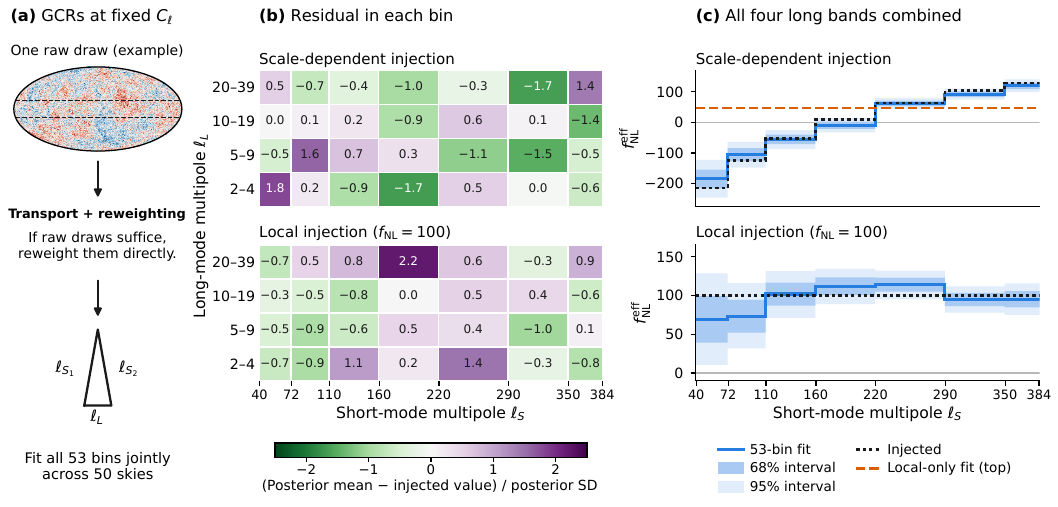}
\caption{Fitting the squeezed bispectrum in bins reveals scale dependence that a single local $\fNL$ misses. (a)~For each input we fit all $53$ bins jointly across skies. (b)~We show the $28$ bins with both short modes in the same band. In each bin, $f_{\mathrm{NL}}^{\mathrm{eff}}$ is the local amplitude giving the same bispectrum. Cells show its posterior mean minus the input in posterior standard deviations. (c)~We combine all four long-mode bands for each short-mode band. Blue lines and shading show posterior means and central $68\%$ and $95\%$ intervals. Dotted lines show the inputs. The orange dashed line in the upper panel shows the result of fitting a single local $\fNL$ across all scales.}
\label{fig:squeezed-bispectrum}
\end{figure*}

\paragraph{Recovery and uncertainty calibration.} For inputs common to Figs.~\ref{fig:diagnosis-cert} and~\ref{fig:template-fnl}, we reuse the masked skies and the first batch of draws for each map. In both figures we keep the Gaussian field and noise fixed for each sky as we vary $\fNL$. In Fig.~\ref{fig:template-fnl}, the initial draws suffice in $93\%$ of cases. For the remaining maps, we take additional draws to reduce sampling noise (Appendix~\ref{app:impl}). We take credible intervals directly from the posterior without calibrating their widths on simulations.

Across ensembles of masked local skies ($|\fNL^{\mathrm{true}}| \le 150$), Fig.~\ref{fig:template-fnl}(a) shows that transport and reweighting with the analytic squeezed-bispectrum prior recover $\fNL$ with an ensemble-mean bias within $\sim 0.1\sigmaFNLzero$ at all amplitudes tested. We compare with KSW using all triangles and the true power spectrum (Appendix~\ref{app:impl}). At zero signal, our root mean square error (RMSE) exceeds that of all-triangle KSW by $4\%$, consistent with the loss of information from omitting non-squeezed triangles. At strong signal ($|\fNL^{\mathrm{true}}|=150$), however, the quadratic $O(K^2)$ term in Eq.~\eqref{eq:exact-logw} normalizes by each sky's realized long modes, reducing the effect of long-mode cosmic variance~\cite{Creminelli2006,ElsnerWandelt2010,Smith2013}. This cuts RMSE by about $10\%$ relative to squeezed-bin KSW, offsetting the weak-signal penalty so that our RMSE is similar to that of true-$C_\ell$ all-triangle KSW.

At strong non-Gaussianity our reported error bars become too narrow [Fig.~\ref{fig:template-fnl}(b)]. Our calibration ratio (the inverse standard deviation of the errors in $1\sigma$ units) falls from $0.96$ at $|\fNL^{\mathrm{true}}|=100$ to $0.86$ at $150$. At $\ell_{\max}=512$ the same injection of $150$ corresponds to a stronger signal ($7.2\sigmaFNLzero$) and the ratio is $0.67$ (Appendix~\ref{app:impl}).

\subsection{Joint power spectrum and \texorpdfstring{$\fNL$}{f\_NL} inference}
\label{sec:stage3-joint}

In real analyses, the power spectrum $C_\ell$ is uncertain. Assuming the wrong large-scale power biases standard fixed-$C_\ell$ cubic $\fNL$ estimators such as KSW, which normalize by the assumed spectrum rather than the realized sky. Our framework handles uncertain power spectra directly by transporting the fields and reweighting joint Gibbs draws $(T_i, c_i) \sim p_0(T, c \given d)$ to infer the bandpower ratios $c_b = C_\ell / C_{\ell,*}$ and $\fNL$ simultaneously. We sample $11$ bandpowers with a log-uniform prior on $[0.1,10]$ for each $c_b$. We rescale the coupling using Eq.~\eqref{eq:kphys}.

At $\fNL^{\mathrm{true}}=100$ we compare the fiducial spectrum with a $20\%$ reduction in power at $\ell\le39$ (Fig.~\ref{fig:joint-power}). We repeat the latter case at $\fNL^{\mathrm{true}}=0$ to test whether the mismatch alone creates a spurious signal.

\paragraph{Bandpower recovery.} Across all three ensembles, joint inference accurately recovers the true bandpowers [Fig.~\ref{fig:joint-power}(a)]. For $\ell \ge 10$, ensemble-averaged posterior means agree with the true spectrum within $\SThreeSignalBoundPct\%$ on the $\fNL=+100$ ensembles ($\SThreeNullMaxBPRelDevBoundPct\%$ in the null test). In the lowest two bins ($\ell < 10$), where few harmonic modes exist, the right-skewed inverse-gamma posterior under $p(c_b) \propto c_b^{-1}$ pulls the posterior mean above truth by a factor of about $\nu_{\mathrm{eff}}/(\nu_{\mathrm{eff}}-2)$ for $\nu_{\mathrm{eff}}$ effective modes. In Fig.~\ref{fig:joint-power}(b) we average the lowest four bandpower ratios with weights proportional to the number of harmonic modes in each band.

\paragraph{Effect on $\fNL$.} On mismatched-$C_\ell$ skies ($\fNL^{\mathrm{true}}=+100$), having $20\%$ lower true large-scale power weakens the squeezed bispectrum at fixed $\fNL$. Fixed-$C_\ell$ KSW gives a mean of $85.7\pm4.5$, $3.2$ standard errors below the input [Fig.~\ref{fig:joint-power}(b,c)]. The joint fit gives $\SThreeDefJointMean\pm\SThreeDefJointPhysBiasSE$, within one standard error of the input. Its mean estimate in the null test is $\SThreeNullJointPhysBias\pm\SThreeNullJointPhysBiasSE$.

Even at fixed $C_{\ell,*}$, transport and reweighting avoid the fixed normalization used by KSW. The quadratic term in Eq.~\eqref{eq:exact-logw} normalizes the cubic statistic using the long modes in each realization. When large-scale power is lower than expected, both the signal and its normalization decrease, leaving the inferred $\fNL$ largely unchanged. On the same skies with $\fNL^{\mathrm{true}}=+100$ and $c_{\mathrm{low}}=0.8$, the mean bias is $\SThreeDefFixMISBias\pm\SThreeDefFixMISBiasSE$. Appendix~\ref{app:impl} tests how the joint fit depends on the rescaling in Eq.~\eqref{eq:kphys} and the bandpower prior.

\subsection{Scale-dependent bispectra and model selection}
\label{sec:stage2-free}

\begin{figure*}[t]
\centering
\includegraphics[width=\textwidth]{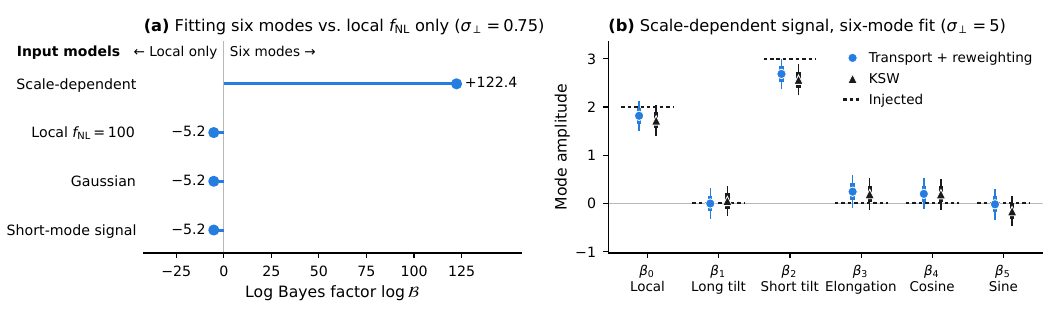}
\caption{The reweighting and field-transport formalism naturally supports Bayesian model comparison and selection. For each of four simulated inputs, we compare the local $\fNL$ model with a more general six-mode model. (a)~Positive $\log\mathcal B$ favors six modes. The five extra modes have independent zero-mean Gaussian priors of width $\sigma_\perp=0.75$. (b)~For the scale-dependent signal, we compare transport and reweighting (using wider priors, $\sigma_\perp=5$) with KSW. Both methods give the largest amplitudes to the two injected modes, local ($\beta_0=2$) and short-scale tilt ($\beta_2=3$). Thick and thin bars show $\pm1$ and $\pm1.96$ standard deviations from the posterior or the calibrated KSW Fisher matrix.}
\label{fig:model-selection}
\end{figure*}

To measure the squeezed bispectrum in individual bins, we fit a common shape across skies for each input. We reuse the skies at $\fNL=0$ and $+100$ from Fig.~\ref{fig:template-fnl}. Two new sets test a scale-dependent signal and whether non-Gaussianity confined to short modes can mimic long--short coupling.

We fix $C_\ell$ here to focus on recovering the bispectrum shape. Using joint Gibbs draws as in Sec.~\ref{sec:stage3-joint}, we could also infer the binned power spectrum and bispectrum simultaneously. For each map we draw a fresh set of raw GCRs and use it for all models. A preliminary estimate determines whether to add transported draws before reweighting [Eq.~\eqref{eq:mis-weight}, Appendix~\ref{app:impl}]. Gaussian simulations calibrate binned KSW and guide the choice of anchors. The credible intervals come from the posterior.

We fit the $53$ bin amplitudes in Eq.~\eqref{eq:sl-law} jointly or describe them with six modes, $\mathbf a=\sum_{i=0}^{5}\beta_i\mathbf u_i$. The first mode alone gives the local model $\mathbf a=\fNL\mathbf t$, where $\mathbf t=\mathbf a_{\mathrm{loc}}$ (Sec.~\ref{sec:field-law}). The next two allow the amplitude to rise or fall with the long or short multipole. The fourth probes its dependence on the ratio of the two short-mode multipoles. The last two describe oscillations in $\log\ell_S$ (Appendix~\ref{app:impl}). We express the amplitude in each bin as an effective local $\fNL$, $f_{\mathrm{NL},q}^{\mathrm{eff}}=a_q/t_q$.

\paragraph{Bispectrum mode recovery.} The $53$-bin fit accurately recovers both the local and scale-dependent squeezed bispectra [Fig.~\ref{fig:squeezed-bispectrum}(b,c)]. For the scale-dependent input $\mathbf{a}_{\mathrm{true}}=2\mathbf{u}_0+3\mathbf{u}_2$, the two largest coefficients in the six-mode fit correspond to the injected modes [Fig.~\ref{fig:model-selection}(b)].

\paragraph{Bayesian model selection.} Because Eq.~\eqref{eq:mis-weight} directly estimates the normalized per-sky marginal likelihood ratio $Z_s(\theta) = p(d_s \given \theta)/p_0(d_s)$, integrating the product of these ratios over a model's parameter prior yields its relative evidence $\mathcal{Z}_{\mathcal{M}}$ and Bayes factor $\mathcal{B}$ against local $\fNL$,
\begin{equation}
\mathcal{Z}_{\mathcal{M}}
= \int p(\theta \given \mathcal{M}) \prod_{s} Z_s(\theta)\, d\theta,
\quad
\mathcal{B} = \frac{\mathcal{Z}_{\mathcal{M}}}{\mathcal{Z}_{\mathrm{loc}}},
\label{eq:bayes-factor}
\end{equation}
where the product runs over independent skies $s$ and the Gaussian reference factors $p_0(d_s)$ cancel in the ratio. Here $\mathcal{M}$ denotes either the six-mode or free per-bin model, sharing the local-$\fNL$ prior along $\mathbf{u}_0$ (a zero-mean Gaussian of width $\sigma_f=150$ on $\beta_0/\|\mathbf t\|$) and assigning a Gaussian prior width $\sigma_\perp$ to the orthogonal departures. We use a broad prior ($\sigma_\perp=5$) for reconstruction and a width comparable to the single-sky Fisher error ($\sigma_\perp=0.75$) for model comparison.

For six modes against local $\fNL$ alone we find $\log\mathcal B=\ShapeSignal$ for the scale-dependent input and about $\ShapeCtrlMax$ for each of the other three inputs [Fig.~\ref{fig:model-selection}(a)]. These joint fits do not measure a false detection rate. At large $\sigma_\perp$, the free per-bin Bayes factor drops more steeply than the six-mode Bayes factor [Appendix~\ref{app:impl}, Fig.~\ref{fig:bf-prior-sweep}]. A wide prior on $52$ extra coefficients spreads probability over many poorly fitting shapes.

\section{Discussion and Outlook}
\label{sec:discussion}

By reusing existing GCR and Gibbs chains, importance reweighting and field transport [Eqs.~\eqref{eq:reweight-identity} and \eqref{eq:transport-identity}--\eqref{eq:mis-weight}] deliver field-level non-Gaussian inference and credible intervals without building a new sampler. The reference prior need not be Gaussian (Sec.~\ref{sec:general-framework}). The framework directly inherits the mask, inhomogeneous noise, and uncertain power spectra of the existing pipeline, as well as non-Gaussian observation likelihoods (which cancel outright in direct reweighting and enter only through evaluable ratios under transport).

When enough draws cover the target, direct reweighting requires no additional linear solves. Transport is most useful when strong non-Gaussianity, large masks, high noise, or extra parameters reduce the ESS.

For the squeezed CMB bispectrum we model how a given large-scale temperature pattern changes the variance of small-scale fluctuations. Any large-scale modulation of small-scale power with a traceless kernel ($\operatorname{tr} K = 0$) admits the same construction. In the unconstrained limit ($\Sigma=I_S$), the field transport maps Gaussian draws into non-Gaussian realizations with the prescribed squeezed bispectrum to leading order, analogous to forward algorithms for generating fields with prescribed higher-order correlations~\cite{SmithZaldarriaga2011,Slepian2024,SlepianGreco2025}. With observational data, the posterior covariance $\Sigma$ concentrates the transformation on masked and noisy modes [Eq.~\eqref{eq:path-a-map}]. Invertibility and a closed-form Jacobian further enable importance reweighting for posterior inference. Combined with matrix-free GCR solves, tested on an asymmetric mask in Appendix~\ref{app:asym}, the approach could extend to CMB polarization, lensing, statistical anisotropy, and galaxy or $21\,\mathrm{cm}$ surveys.

Adopted here for its analytic normalization and closed-form transport, the present conditional prior targets squeezed couplings at leading order. We underestimate uncertainties at high signal strength [Fig.~\ref{fig:template-fnl}(b)]. Tests in Appendix~\ref{app:impl} suggest that the approximate conditional prior is the main limitation here. The reweighting framework itself is not limited to analytic squeezed-limit priors. For strong higher-order terms, non-squeezed shapes such as equilateral triangles, or high-dimensional problems with poor overlap, we can combine the same reweighting framework with normalizing-flow priors, conditioned transports~\cite{ElMoselhyMarzouk2012}, or annealed importance sampling~\cite{Neal2001}.

More broadly, our framework complements optimal estimators for higher-order spectra. These include KSW and binned bispectrum estimators~\cite{KSW2005,Bucher2010} as well as mask-free binned bispectrum and trispectrum estimators~\cite{Philcox2023}. Binned methods can measure general bispectrum and trispectrum configurations without constructing a normalized field prior. Likelihood-based field-level inference, whether by direct sampling~\cite{ElsnerWandelt2010,Andrews2023} or by GCR transport and reweighting, instead targets the full posterior under a non-Gaussian field prior. Reusing existing Gibbs chains further provides direct Bayes factors and joint power spectrum inference. Conditioning on the long modes with the rescaled coupling [Eq.~\eqref{eq:kphys}] eliminates the bias in $\fNL$ from normalizing KSW with the wrong large-scale power [Fig.~\ref{fig:joint-power}].

\begin{acknowledgments}
This result is part of a project that has received funding from the European Research Council (ERC) under the European Union's Horizon Europe research and innovation programme (Grant agreement No.~101230168; ZZ, PB). AI tools (Gemini and OpenAI models) were used to implement and test code, produce figures, and critically review and improve drafts. Code and figure data will be made publicly available upon publication.
\end{acknowledgments}

\appendix

\section{Implementation and Diagnostic Checks}
\label{app:impl}

\begin{table*}[t]
\caption{Fixed-$C_\ell$ benchmark against MCMC at $\ell_{\max}=512$. Rows 1--3 give the higher cost, lower ESS and larger errors for two masked skies with $\fNL^{\rm true}=+100$. CPU times sum over workers and exclude final sample combination in rows 1--2. Row 3 gives the median over eight disjoint subsets per sky, with the mean $\log Z$ offset removed in each subset. Row 4 gives the average CPU time per map and median ESS for $50$ skies simulated at several values of $\fNL$. Parentheses show the middle $50\%$ of ESS values.}
\label{tab:perf}
\begin{ruledtabular}
\begin{tabular}{lccccc}
Setup & CPU-s & Cost ratio & ESS & $\max|\Delta\log Z|$ & $|\Delta\hat f_{\mathrm{NL}}^{\mathrm{MAP}}|$ \\
\hline
MCMC (9 fixed $\fNL$ values, 18 chains) & $\BenchPathBHighCPUS$ & $1$ & $\RThreeHighMinNeff$ & Ref. & Ref. \\
5 fixed anchors ($N=512$) & $\RThreeFamHighPAWorkerS$ & $\sim 1/4$ & $\RThreeFamHighMapOuterESS$ & $\RThreeFamHighMaxDelta$ & $\RThreeFeatHighAbsModeErr$ \\
3 fixed anchors ($N=64$) & -- & -- & $\ProdThreeAncFamESS$ & $\ProdThreeAncFamShapeD$ & $\ProdThreeAncFamModeErr$ \\
3 adaptive anchors & $\BenchHighCPUS$ & $\sim 1/\BenchSpeedupHigh$ & $\BenchHighESSMed$ ($\BenchHighESSPTwentyFive$--$\BenchHighESSPSeventyFive$) & -- & -- \\
\end{tabular}
\end{ruledtabular}
\end{table*}

\paragraph{Map diagnostics.} On the first masked sky at $\fNL^{\mathrm{true}}=+100$, we smooth the Wiener-filtered large-scale temperature with a $6^\circ$ Gaussian. Its sign defines the cold and warm regions in Fig.~\ref{fig:mechanism}(c,d). Each draw retains its own long modes.

We average the squared small-scale temperature with equal weights in (c) and normalized importance weights in (d) [Eq.~\eqref{eq:transport-weight}, $f_a=\fNL=+100$, $\mathrm{ESS}=38.4$]. We smooth the mean power with the same window before taking the square root. Near the mask boundary this includes observed pixels. Regional rms values are the square roots of area-weighted mean powers.

To isolate transport, we give raw and transported GCRs equal weights across the masked skies at $\fNL^{\rm true}=+100$. We group masked pixels by the sign of each draw's unsmoothed large-scale temperature within $\pm120\,\mu\mathrm{K}$ and average power over area, draws and skies before taking the square root. Transport increases the cold minus warm rms difference by $0.73\,\mu\mathrm{K}$. A second set of draws gives the same increase to within $0.01\,\mu\mathrm{K}$.

\paragraph{MCMC reference, joint Gibbs, and Taylor precision.} At each of nine $\fNL$ values spanning $[-200,200]$, we sample $S\given L,d,\fNL$ by preconditioned conjugate gradients and update $L$ at fixed $\epsilon=S-\mu_{S\given L,d}$ by a preconditioned Crank--Nicolson step~\cite{Cotter2013}. We combine the chains using the multistate Bennett acceptance ratio~\cite{ShirtsChodera2008}. For $\partial_{\fNL}\log w$, we estimate ESS from both chains at each amplitude and find split $\hat R<1.007$.

Table~\ref{tab:perf} reports the minimum MCMC ESS across amplitudes. We evaluate the importance sampling ESS at the MCMC peak in row 2 and at each fit's own peak in rows 3--4. The fixed anchors are $0,\pm100,\pm200$ or $0,100,200$. We compare $\log Z$ within five log units of the MCMC peak.

Both fits in Sec.~\ref{sec:stage3-joint} use a flat prior on $\fNL$ over $[-300,300]$. The joint Gibbs chain alternates truncated inverse-gamma draws of $c_b\given T$ with Cholesky solves for $T\given c,d$ ($\hat R\le\SThreeFeatMaxRhat$ in a four-chain test). We discard $24$ steps and retain every third draw. We fix $\Sigma$ at the mean spectrum of the last $12$ discarded steps. To set the three joint-fit anchors, we divide the squeezed-bin KSW estimate by the mean of the four lowest bandpower ratios in this burn-in spectrum, with a minimum divisor of $0.5$. We use each draw's spectrum for $\mu$, the coupling and the weights.

We approximate $W$ and its inverse by Taylor polynomials of degree $m=6$ ($4$ in Sec.~\ref{sec:stage3-joint}). We expand Eq.~\eqref{eq:exact-logw} to fourth order in Figs.~\ref{fig:mechanism}--\ref{fig:joint-power} and Appendix~\ref{app:asym}. On one masked sky at $\ell_{\max}=384$, we kept the fourth-order log weights and varied $m$. For $m=4$ and $6$, $\log\hat Z$ agreed with the $m=8$ result to within $2\times10^{-7}$ over the top five log units.

For $c_{\rm low}=0.8$ and $\fNL^{\rm true}=100$, whitening with the sampled spectrum while keeping the coupling at $K_*$ overstates the modulation. On the same Gibbs draws, rescaling the coupling [Eq.~\eqref{eq:kphys}] raises the mean estimate by $\SThreeDefPairedVsWhiteMean\pm\SThreeDefPairedVsWhiteSE$, consistent with $100(1-\sqrt{0.8})=10.6$. Refitting the same skies with an $\mathrm{Inv\text{-}Gamma}(2,1)$ bandpower prior shifts the mean by $+0.2\pm0.5$. Errors are standard errors of paired differences.

\paragraph{Local-$\fNL$ calibration and scaling checks.} We use a flat prior on $[-350,350]$ for Figs.~\ref{fig:diagnosis-cert} and~\ref{fig:template-fnl}. A KSW estimate from squeezed triangles sets the three anchors for transport. In Fig.~\ref{fig:template-fnl} the inputs are $\fNL^{\rm true}=0,+10,+25,\pm50,\pm100,\pm150$. At $\ell_{\max}=512$ we omit $+10$ and $+25$ and use $48$ draws per batch instead of $50$. The calibration includes the $310$ analyses timed for row 4 of Table~\ref{tab:perf} plus $20$ more skies at each of $\pm50$. We stop when the ESS at the posterior peak reaches $20$ or after three batches. It remains below $20$ in $\RFourLowBelowTarget$ of $450$ analyses at $384$ and $\RFourHighBelowTarget$ of $350$ at $512$. We resample skies $30{,}000$ times per amplitude, keeping methods and paired signs together, and report the 16th and 84th percentiles.

Both KSW estimates use the true $C_\ell$, exact inverse-covariance filtering and an exact linear correction. We estimate the zero-signal variance from $1{,}000$ Gaussian simulations and the response from $128$ independent simulations. Using all triangles gives $\sigmaFNLzero=\CalLowFullSigmaZero$ at $384$ and $\CalHighFullSigmaZero$ at $512$. For the calibrated KSW likelihood in Fig.~\ref{fig:template-fnl}(b), we fit an odd cubic in $\fNL$ for the mean and an even quartic for the variance. At $|\fNL^{\rm true}|=150$, the ratios of our RMSE to that of KSW at $384$ and $512$ are $\FamBootLowFullRatio$ and $\FamBootHighFullRatio$ for all triangles, and $\FamBootLowSubRatio$ and $\FamBootHighSubRatio$ for squeezed bins.

At $\ell_{\max}=512$ the calibration ratio falls from $0.81$ at $|\fNL^{\rm true}|=100$ to $\StepFourPhysOrigCalRatio$ at $150$. At $150$, repeating the $10$ analyses with peak $\mathrm{ESS}<20$ using $288$ draws raised the ratio across all $100$ analyses only to $\StepFourPhysUpdCalRatio$. On $40$ skies drawn from the prior used for inference [Eq.~\eqref{eq:sl-law}], the ratio was $\StepFourMatchedCalRatio$. This suggests that prior mismatch matters more than sampling error in this test.

\begin{figure}[t]
\centering
\includegraphics[width=\columnwidth]{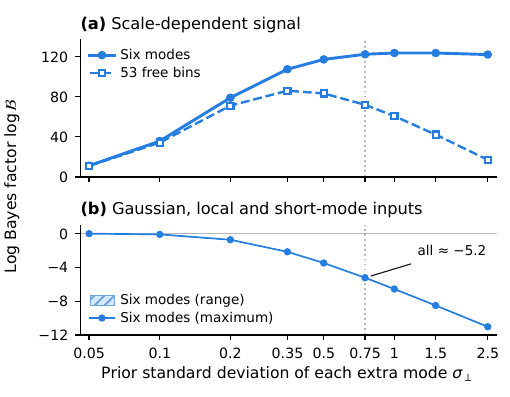}
\caption{Field-level Bayes factors relative to the local model as we vary the prior width of each extra mode. We reuse the skies and draws of Fig.~\ref{fig:model-selection}(a), where $\sigma_\perp=0.75$ (dotted). (a)~Six modes and $53$ free bins for the scale-dependent input. (b)~The three inputs (Gaussian, local and short-mode) give nearly identical Bayes factors. Their range is narrower than the plotted line, which shows their maximum.}
\label{fig:bf-prior-sweep}
\end{figure}

\paragraph{Free-bin kernels and model selection.} Each band $b$ defines an inverse-variance-filtered map $M_b$. Each squeezed bin $q = (\alpha, j, k)$ then defines a symmetric traceless kernel $K_q(L)$ through the cubic statistic $X_q$, the sky integral of three band maps,
\begin{equation}
\begin{aligned}
M_b(\hat{n}) &= \sum_{\ell \in b,\, m} \frac{z_{\ell m}}{\sqrt{C_\ell}}\, Y_{\ell m}(\hat{n}), \\
X_q &= \frac{1}{2}S^{\mathsf{T}} K_q(L) S = \frac{1}{\mathcal{N}_q}\int d\hat{n}\, M_\alpha(\hat{n})\, M_j(\hat{n})\, M_k(\hat{n}),
\end{aligned}
\label{eq:app-kq}
\end{equation}
where $Y_{\ell m}$ are real orthonormal spherical harmonics, $M_\alpha$ is built from $L$, $M_{j,k}$ from $S$, and $\mathcal{N}_q$ sets the full-sky variance to $\operatorname{Var}_0[X_q] = 1$.

We construct the six modes~\cite{Fergusson2010} from $\mathbf t$ and five variations. We multiply $\mathbf t$ in turn by $\log\ell_L$, $\log\ell_S$, $|\log(\ell_{S_1}/\ell_{S_2})|$, and a cosine and a sine spanning one period in $\log\ell_S$. We use band centers and set $\ell_S=\sqrt{\ell_{S_1}\ell_{S_2}}$. Gram--Schmidt orthonormalization in the full-sky Gaussian Fisher metric gives each $\beta_i$ unit Fisher error.

We draw the scale-dependent skies from Eq.~\eqref{eq:sl-law}. For the short-mode signal, we square the whitened short-mode map, remove its mean, keep $\ell>39$ and normalize to unit rms per real mode. We add $0.05$ times this field to the Gaussian modes before restoring the spectrum.

For Fig.~\ref{fig:model-selection}(b), we estimate the covariance $F$ of the binned cubic scores $\mathbf s$ from $2{,}400$ Gaussian simulations with the same mask and noise. With $U=[\mathbf u_0,\ldots,\mathbf u_5]$ and $F_6=U^{\mathsf T}FU$, we average the single-sky KSW estimates $\hat{\boldsymbol\beta}=F_6^{-1}U^{\mathsf T}\mathbf s$ over skies.

For anchor selection only, we shrink each map's estimate to $\boldsymbol\beta_{\rm JS}=\max(0,1-4/Q)\hat{\boldsymbol\beta}$, where $Q=\hat{\boldsymbol\beta}^{\mathsf T}F_6\hat{\boldsymbol\beta}$. We always include zero. If $\|\boldsymbol\beta_{\rm JS}\|\ge0.65$, we add $\boldsymbol\beta_{\rm JS}$ and, for $Q>10$, also $1.45\boldsymbol\beta_{\rm JS}$. We limit the length of each anchor vector to $7.5$. If two anchors coincide, we keep both.

For Fig.~\ref{fig:squeezed-bispectrum}(c), we compute $\sum_\alpha t_q a_q/\sum_\alpha t_q^2$ at $q=(\alpha,j,j)$ for each joint draw before taking weighted quantiles. We expand Eq.~\eqref{eq:exact-logw} to second order for free bins and fourth order for six modes, using the same draws and order for each local comparison. We integrate the local amplitude on a grid. For each $d$-parameter alternative we draw $4{,}096$ importance samples from a Student distribution with $2.5d$ degrees of freedom, centred on the posterior mode with inverse curvature as scale matrix.

In Figs.~\ref{fig:squeezed-bispectrum}--\ref{fig:bf-prior-sweep}, the ESS for parameter integration exceeds $\ShapeMinParameterESS$. For the scale-dependent input at $\sigma_\perp=5$, the minimum ESS for field draws at the posterior mean is $\ShapeBinsMin$ for free bins and $\ShapeSixMin$ for six modes. In Fig.~\ref{fig:model-selection}(a) changing the integration seed shifts $\log\mathcal B$ by at most $\ShapeSeedDelta$, while halving the GCRs per map shifts it by up to $\ShapeHalfDelta$.

\section{Asymmetric Masks and Matrix-Free Implementation}
\label{app:asym}

An asymmetric mask couples different $m$ modes. We use $\ell_{\max}=128$ so that we can also solve the full system directly. We keep the $10'$ beam and $\ell_{\rm cut}=39$. A Galactic band of varying centre and width and four point-source discs leave $82\%$ of the sky visible. The noise varies with longitude and latitude.

We use the direct solver to test coverage on $\GMN$ skies drawn from Eq.~\eqref{eq:sl-law}, using a uniform prior on $\fNL$ over $[-300,300]$ for both simulation and inference. Per sky, $16$ preliminary draws set three anchors and $64$ fresh draws estimate the posterior. The $68\%$ and $95\%$ intervals contain the input in $\GMCovSixtyEight\pm\GMCovSixtyEightSE\%$ and $\GMCovNinetyFive\pm\GMCovNinetyFiveSE\%$ of cases.

The matrix-free solver uses spherical harmonic transforms and conjugate gradients (tolerance $10^{-7}$ for $\Sigma$). We estimate $g$ in Eq.~\eqref{eq:path-a-jac} once per mask from $256$ independent $\mathcal N(0,\Sigma)$ draws. For three test skies we use the same $32$ GCRs per sky in both calculations. Within five log units of the peak, the matrix-free and direct estimates of $\log\hat Z$ differ by at most $\GMMFMaxDLogZ$.

\bibliographystyle{apsrev4-2}
\bibliography{refs}

\end{document}

%% file: macros.tex
\newcommand{\RThreeFeatHighAbsModeErr}{0.6}

\newcommand{\RThreeFamHighMapOuterESS}{112.3}

\newcommand{\RThreeFamHighMaxDelta}{0.13}

\newcommand{\RThreeHighMinNeff}{128}

\newcommand{\CalLowFullSigmaZero}{28.1}

\newcommand{\CalHighFullSigmaZero}{20.7}

\newcommand{\RFourLowBelowTarget}{2}

\newcommand{\RFourHighBelowTarget}{11}

\newcommand{\ShapeSignal}{+122.4}

\newcommand{\ShapeCtrlMax}{-5.2}

\newcommand{\ShapeBinsMin}{4.4}

\newcommand{\ShapeSixMin}{4.5}
\newcommand{\ShapeMinParameterESS}{3{,}580}
\newcommand{\ShapeSeedDelta}{0.01}
\newcommand{\ShapeHalfDelta}{2.4}

\newcommand{\BenchHighCPUS}{443}
\newcommand{\BenchHighWall}{22.1}
\newcommand{\BenchPathBHighCPUS}{42,500}
\newcommand{\BenchSpeedupHigh}{96}

\newcommand{\SThreeSignalBoundPct}{0.8}
\newcommand{\SThreeDefJointMean}{100.9}

\newcommand{\SThreeFeatMaxRhat}{1.025}

\newcommand{\SThreeDefJointPhysBiasSE}{4.5}

\newcommand{\SThreeDefFixMISBias}{+5.0}
\newcommand{\SThreeDefFixMISBiasSE}{5.3}

\newcommand{\SThreeNullMaxBPRelDevBoundPct}{0.6}

\newcommand{\SThreeNullJointPhysBias}{+1.0}
\newcommand{\SThreeNullJointPhysBiasSE}{5.1}

\newcommand{\RThreeFamHighPAWorkerS}{10,617}

\newcommand{\ProdThreeAncFamShapeD}{0.32}

\newcommand{\ProdThreeAncFamESS}{20.1}

\newcommand{\ProdThreeAncFamModeErr}{1.6}

\newcommand{\FamBootLowSubRatio}{0.895}

\newcommand{\FamBootLowFullRatio}{0.946}

\newcommand{\FamBootHighSubRatio}{0.918}

\newcommand{\FamBootHighFullRatio}{0.985}

\newcommand{\GMN}{200}

\newcommand{\GMCovSixtyEight}{73}
\newcommand{\GMCovSixtyEightSE}{3}
\newcommand{\GMCovNinetyFive}{95}
\newcommand{\GMCovNinetyFiveSE}{2}

\newcommand{\GMMFMaxDLogZ}{0.04}

\newcommand{\RegOneFullHiESSOneFiftyPct}{95}

\newcommand{\RegOneMaskStrongESSOneFiftyPct}{8}
\newcommand{\RegOneMaskStrongRatioOneFifty}{0.896}
\newcommand{\RegOneMaskStrongRatioOneFiftySE}{0.017}
\newcommand{\RegOneMaskStrongPARatioOneFifty}{0.987}
\newcommand{\RegOneMaskStrongPARatioOneFiftySE}{0.020}
\newcommand{\RegOneMaskStrongMISESSOneFiftyPct}{48}
\newcommand{\RegOneDirectSixtyFourCPUS}{16}
\newcommand{\RegOneDirectWithGCRSixtyFourCPUS}{17}

\newcommand{\BenchHighESSMed}{33.4}
\newcommand{\BenchHighESSPTwentyFive}{27.2}
\newcommand{\BenchHighESSPSeventyFive}{42.1}

\newcommand{\SThreeDefPairedVsWhiteMean}{+9.1}
\newcommand{\SThreeDefPairedVsWhiteSE}{1.2}

\newcommand{\StepFourMatchedCalRatio}{0.88}

\newcommand{\StepFourPhysOrigCalRatio}{0.67}

\newcommand{\StepFourPhysUpdCalRatio}{0.68}

%% file: refs.bib
@article{HoffmanRibak1991,
    author = {Hoffman, Yehuda and Ribak, Erez},
    title = {{Constrained realizations of Gaussian fields - A simple algorithm}},
    journal = {\apjl},
    volume = {380},
    pages = {L5},
    year = {1991},
    doi = {10.1086/186160}
}

@misc{Leclercq2025,
    author = {Florent Leclercq},
    title = {{Field-level inference in cosmology}},
    year = {2025},
    doi = {10.48550/arXiv.2509.13435},
    eprint = {2509.13435},
    archivePrefix = {arXiv},
    primaryClass = {astro-ph.CO}
}

@article{Park2023,
    author = {Park, Core Francisco and Allys, Erwan and Villaescusa-Navarro, Francisco and Finkbeiner, Douglas},
    title = {{Quantification of High-dimensional Non-Gaussianities and Its Implication to Fisher Analysis in Cosmology}},
    journal = {\apj},
    volume = {946},
    number = {2},
    pages = {107},
    year = {2023},
    doi = {10.3847/1538-4357/acbe3b},
    eprint = {2204.05435},
    archivePrefix = {arXiv},
    primaryClass = {astro-ph.CO}
}

@article{Sellentin2018,
    author = {Sellentin, Elena and Heavens, Alan F.},
    title = {{On the insufficiency of arbitrarily precise covariance matrices: non-Gaussian weak-lensing likelihoods}},
    journal = {\mnras},
    volume = {473},
    number = {2},
    pages = {2355--2363},
    year = {2018},
    doi = {10.1093/mnras/stx2491},
    eprint = {1707.04488},
    archivePrefix = {arXiv},
    primaryClass = {astro-ph.CO}
}

@article{Racine2016,
    author = {Racine, B. and Jewell, J. B. and Eriksen, H. K. and Wehus, I. K.},
    title = {{Cosmological Parameters from CMB Maps without Likelihood Approximation}},
    journal = {\apj},
    volume = {820},
    number = {1},
    pages = {31},
    year = {2016},
    doi = {10.3847/0004-637X/820/1/31},
    eprint = {1512.06619},
    archivePrefix = {arXiv},
    primaryClass = {astro-ph.CO}
}

@article{Leclercq2021,
    author = {Leclercq, Florent and Heavens, Alan},
    title = {{On the accuracy and precision of correlation functions and field-level inference in cosmology}},
    journal = {\mnras},
    volume = {506},
    number = {1},
    pages = {L85--L90},
    year = {2021},
    doi = {10.1093/mnrasl/slab081},
    eprint = {2103.04158},
    archivePrefix = {arXiv},
    primaryClass = {astro-ph.CO}
}

@article{Porqueres2022,
    author = {Porqueres, Natalia and Heavens, Alan and Mortlock, Daniel and Lavaux, Guilhem},
    title = {{Lifting weak lensing degeneracies with a field-based likelihood}},
    journal = {\mnras},
    volume = {509},
    number = {3},
    pages = {3194--3202},
    year = {2022},
    doi = {10.1093/mnras/stab3234},
    eprint = {2108.04825},
    archivePrefix = {arXiv},
    primaryClass = {astro-ph.CO}
}

@misc{Andrews2026,
    author = {Adam Andrews and Jens Jasche and Guilhem Lavaux and William Coulton and Francisco Villaescusa-Navarro and Marco Baldi and Drew Jamieson and Gabriel Jung and Dionysios Karagiannis and Florent Leclercq and Michele Liguori and Marco Marinucci and Benjamin Wandelt},
    title = {{Field-Level Inference of Primordial Non-Gaussianity with the Quijote Simulation Suite}},
    year = {2026},
    doi = {10.48550/arXiv.2603.20855},
    eprint = {2603.20855},
    archivePrefix = {arXiv},
    primaryClass = {astro-ph.CO}
}

@article{Carron2013,
    author = {Carron, J.},
    title = {{On the assumption of Gaussianity for cosmological two-point statistics and parameter dependent covariance matrices}},
    journal = {\aap},
    volume = {551},
    pages = {A88},
    year = {2013},
    doi = {10.1051/0004-6361/201220538},
    eprint = {1204.4724},
    archivePrefix = {arXiv},
    primaryClass = {astro-ph.CO}
}

@article{Jewell2004,
    author = {Jewell, J. and Levin, S. and Anderson, C. H.},
    title = {{Application of Monte Carlo Algorithms to the Bayesian Analysis of the Cosmic Microwave Background}},
    journal = {\apj},
    volume = {609},
    number = {1},
    pages = {1--14},
    year = {2004},
    doi = {10.1086/383515},
    eprint = {astro-ph/0209560},
    archivePrefix = {arXiv}
}

@article{Wandelt2004,
    author = {Wandelt, Benjamin D. and Larson, David L. and Lakshminarayanan, Arun},
    title = {{Global, exact cosmic microwave background data analysis using Gibbs sampling}},
    journal = {\prd},
    volume = {70},
    number = {8},
    pages = {083511},
    year = {2004},
    doi = {10.1103/PhysRevD.70.083511},
    eprint = {astro-ph/0310080},
    archivePrefix = {arXiv}
}

@article{Eriksen2004,
    author = {Eriksen, H. K. and O'Dwyer, I. J. and Jewell, J. B. and Wandelt, B. D. and Larson, D. L. and G{\'o}rski, K. M. and Levin, S. and Banday, A. J. and Lilje, P. B.},
    title = {{Power Spectrum Estimation from High-Resolution Maps by Gibbs Sampling}},
    journal = {\apjs},
    volume = {155},
    number = {2},
    pages = {227--241},
    year = {2004},
    doi = {10.1086/425219},
    eprint = {astro-ph/0407028},
    archivePrefix = {arXiv}
}

@article{Kennedy2023,
    author = {Kennedy, Fraser and Bull, Philip and Wilensky, Michael J. and Burba, Jacob and Choudhuri, Samir},
    title = {{Statistical Recovery of 21 cm Visibilities and Their Power Spectra with Gaussian-constrained Realizations and Gibbs Sampling}},
    journal = {\apjs},
    volume = {266},
    number = {2},
    pages = {23},
    year = {2023},
    doi = {10.3847/1538-4365/acc324},
    eprint = {2211.05088},
    archivePrefix = {arXiv},
    primaryClass = {astro-ph.CO}
}

@article{KSW2005,
    author = {Komatsu, E. and Spergel, D. N. and Wandelt, B. D.},
    title = {{Measuring Primordial Non-Gaussianity in the Cosmic Microwave Background}},
    journal = {\apj},
    volume = {634},
    number = {1},
    pages = {14--19},
    year = {2005},
    doi = {10.1086/491724},
    eprint = {astro-ph/0305189},
    archivePrefix = {arXiv}
}

@article{SmithZaldarriaga2011,
    author = {Smith, Kendrick M. and Zaldarriaga, Matias},
    title = {{Algorithms for bispectra: forecasting, optimal analysis and simulation}},
    journal = {\mnras},
    volume = {417},
    number = {1},
    pages = {2--19},
    year = {2011},
    doi = {10.1111/j.1365-2966.2010.18175.x},
    eprint = {astro-ph/0612571},
    archivePrefix = {arXiv}
}

@inproceedings{VeachGuibas1995,
    author = {Veach, Eric and Guibas, Leonidas J.},
    title = {{Optimally combining sampling techniques for Monte Carlo rendering}},
    booktitle = {Proceedings of the 22nd annual conference on Computer graphics and interactive techniques (SIGGRAPH '95)},
    publisher = {ACM Press},
    pages = {419--428},
    year = {1995},
    doi = {10.1145/218380.218498}
}

@article{ShirtsChodera2008,
    author = {Shirts, Michael R. and Chodera, John D.},
    title = {{Statistically optimal analysis of samples from multiple equilibrium states}},
    journal = {\jcp},
    volume = {129},
    number = {12},
    pages = {124105},
    year = {2008},
    doi = {10.1063/1.2978177},
    eprint = {0801.1426},
    archivePrefix = {arXiv},
    primaryClass = {physics.comp-ph}
}

@article{Cotter2013,
    author = {Cotter, S. L. and Roberts, G. O. and Stuart, A. M. and White, D.},
    title = {{MCMC Methods for Functions: Modifying Old Algorithms to Make Them Faster}},
    journal = {Stat. Sci.},
    volume = {28},
    number = {3},
    pages = {424--446},
    year = {2013},
    doi = {10.1214/13-sts421},
    eprint = {1202.0709},
    archivePrefix = {arXiv},
    primaryClass = {stat.CO}
}

@article{Creminelli2006,
    author = {Creminelli, Paolo and Senatore, Leonardo and Zaldarriaga, Matias},
    title = {{Estimators for local non-Gaussianities}},
    journal = {JCAP},
    volume = {2007},
    number = {03},
    pages = {019},
    year = {2007},
    doi = {10.1088/1475-7516/2007/03/019},
    eprint = {astro-ph/0606001},
    archivePrefix = {arXiv}
}

@article{ElsnerWandelt2010,
    author = {Elsner, Franz and Wandelt, Benjamin D.},
    title = {{Local non-Gaussianity in the Cosmic Microwave Background the Bayesian way}},
    journal = {\apj},
    volume = {724},
    number = {2},
    pages = {1262--1269},
    year = {2010},
    doi = {10.1088/0004-637X/724/2/1262},
    eprint = {1010.1254},
    archivePrefix = {arXiv},
    primaryClass = {astro-ph.CO}
}

@article{Smith2013,
    author = {Smith, Tristan L. and Grin, Daniel and Kamionkowski, Marc},
    title = {{Improved estimator for non-Gaussianity in cosmic microwave background observations}},
    journal = {\prd},
    volume = {87},
    number = {6},
    pages = {063003},
    year = {2013},
    doi = {10.1103/PhysRevD.87.063003},
    eprint = {1211.3417},
    archivePrefix = {arXiv},
    primaryClass = {astro-ph.CO}
}

@article{Planck2018NG,
    author = {{Planck Collaboration} and Akrami, Y. and others},
    title = {{Planck 2018 results. IX. Constraints on primordial non-Gaussianity}},
    journal = {\aap},
    volume = {641},
    pages = {A9},
    year = {2020},
    doi = {10.1051/0004-6361/201935891},
    eprint = {1905.05697},
    archivePrefix = {arXiv},
    primaryClass = {astro-ph.CO}
}

@inproceedings{OrchardWoodbury1972,
    author = {Orchard, Terence and Woodbury, Max A.},
    title = {{A missing information principle: theory and applications}},
    booktitle = {Proceedings of the Sixth Berkeley Symposium on Mathematical Statistics and Probability, Volume 1: Theory of Statistics},
    publisher = {University of California Press},
    pages = {697--716},
    year = {1972},
    doi = {10.1525/9780520325883-036}
}

@article{Louis1982,
    author = {Louis, Thomas A.},
    title = {{Finding the Observed Information Matrix When Using the EM Algorithm}},
    journal = {J. R. Stat. Soc. B},
    volume = {44},
    number = {2},
    pages = {226--233},
    year = {1982},
    doi = {10.1111/j.2517-6161.1982.tb01203.x}
}

@article{ElMoselhyMarzouk2012,
    author = {El Moselhy, Tarek A. and Marzouk, Youssef M.},
    title = {{Bayesian inference with optimal maps}},
    journal = {J. Comput. Phys.},
    volume = {231},
    number = {23},
    pages = {7815--7850},
    year = {2012},
    doi = {10.1016/j.jcp.2012.07.022},
    eprint = {1109.1516},
    archivePrefix = {arXiv},
    primaryClass = {stat.CO}
}

@article{Neal2001,
    author = {Neal, Radford M.},
    title = {{Annealed importance sampling}},
    journal = {Stat. Comput.},
    volume = {11},
    number = {2},
    pages = {125--139},
    year = {2001},
    doi = {10.1023/a:1008923215028}
}

@article{Bucher2010,
    author = {Bucher, Martin and van Tent, Bartjan and Carvalho, Carla Sofia},
    title = {{Detecting bispectral acoustic oscillations from inflation using a new flexible estimator}},
    journal = {\mnras},
    volume = {407},
    number = {4},
    pages = {2193--2206},
    year = {2010},
    doi = {10.1111/j.1365-2966.2010.17089.x},
    eprint = {0911.1642},
    archivePrefix = {arXiv},
    primaryClass = {astro-ph.CO}
}

@article{Bucher2016,
    author = {Bucher, Martin and Racine, Benjamin and van Tent, Bartjan},
    title = {{The binned bispectrum estimator: template-based and non-parametric CMB non-Gaussianity searches}},
    journal = {JCAP},
    volume = {2016},
    number = {05},
    pages = {055},
    year = {2016},
    doi = {10.1088/1475-7516/2016/05/055},
    eprint = {1509.08107},
    archivePrefix = {arXiv},
    primaryClass = {astro-ph.CO}
}

@article{Lewis2000,
    author = {Lewis, Antony and Challinor, Anthony and Lasenby, Anthony},
    title = {{Efficient Computation of Cosmic Microwave Background Anisotropies in Closed Friedmann-Robertson-Walker Models}},
    journal = {Astrophys. J.},
    volume = {538},
    number = {2},
    pages = {473--476},
    year = {2000},
    doi = {10.1086/309179},
    eprint = {astro-ph/9911177},
    archivePrefix = {arXiv}
}

@article{ElsnerWandelt2009,
    author = {Elsner, Franz and Wandelt, Benjamin D.},
    title = {{IMPROVED SIMULATION OF NON-GAUSSIAN TEMPERATURE AND POLARIZATION COSMIC MICROWAVE BACKGROUND MAPS}},
    journal = {Astrophys. J. Suppl.},
    volume = {184},
    number = {2},
    pages = {264--270},
    year = {2009},
    doi = {10.1088/0067-0049/184/2/264},
    eprint = {0909.0009},
    archivePrefix = {arXiv},
    primaryClass = {astro-ph.CO}
}

@article{Fergusson2010,
    author = {Fergusson, J. R. and Liguori, M. and Shellard, E. P. S.},
    title = {{General CMB and primordial bispectrum estimation: Mode expansion, map making, and measures of $F_{NL}$}},
    journal = {\prd},
    volume = {82},
    number = {2},
    pages = {023502},
    year = {2010},
    doi = {10.1103/PhysRevD.82.023502},
    eprint = {0912.5516},
    archivePrefix = {arXiv},
    primaryClass = {astro-ph.CO}
}

@article{Christensen2001,
    author = {Christensen, Nelson and Meyer, Renate and Knox, Lloyd and Luey, Ben},
    title = {{Bayesian methods for cosmological parameter estimation from cosmic microwave background measurements}},
    journal = {Class. Quant. Grav.},
    volume = {18},
    number = {14},
    pages = {2677--2688},
    year = {2001},
    doi = {10.1088/0264-9381/18/14/306},
    eprint = {astro-ph/0103134},
    archivePrefix = {arXiv}
}

@article{LewisBridle2002,
    author = {Lewis, Antony and Bridle, Sarah},
    title = {{Cosmological parameters from CMB and other data: A Monte Carlo approach}},
    journal = {Phys. Rev. D},
    volume = {66},
    number = {10},
    pages = {103511},
    year = {2002},
    doi = {10.1103/PhysRevD.66.103511},
    eprint = {astro-ph/0205436},
    archivePrefix = {arXiv}
}

@article{Wraith2009,
    author = {Wraith, Darren and Kilbinger, Martin and Benabed, Karim and Capp{\'e}, Olivier and Cardoso, Jean-Fran{\c{c}}ois and Fort, Gersende and Prunet, Simon and Robert, Christian P.},
    title = {{Estimation of cosmological parameters using adaptive importance sampling}},
    journal = {Phys. Rev. D},
    volume = {80},
    number = {2},
    pages = {023507},
    year = {2009},
    doi = {10.1103/PhysRevD.80.023507},
    eprint = {0903.0837},
    archivePrefix = {arXiv},
    primaryClass = {astro-ph.CO}
}

@article{Kilbinger2010,
    author = {Kilbinger, Martin and Wraith, Darren and Robert, Christian P. and Benabed, Karim and Capp{\'e}, Olivier and Cardoso, Jean-Fran{\c{c}}ois and Fort, Gersende and Prunet, Simon and Bouchet, Fran{\c{c}}ois R.},
    title = {{Bayesian model comparison in cosmology with Population Monte Carlo}},
    journal = {Mon. Not. Roy. Astron. Soc.},
    volume = {405},
    pages = {2381},
    year = {2010},
    doi = {10.1111/j.1365-2966.2010.16605.x},
    eprint = {0912.1614},
    archivePrefix = {arXiv},
    primaryClass = {astro-ph.CO}
}

@article{BucherLouis2012,
    author = {Bucher, Martin and Louis, Thibaut},
    title = {{Filling in cosmic microwave background map missing data using constrained Gaussian realizations}},
    journal = {Mon. Not. Roy. Astron. Soc.},
    volume = {424},
    number = {3},
    pages = {1694--1713},
    year = {2012},
    doi = {10.1111/j.1365-2966.2012.21138.x},
    eprint = {1109.0286},
    archivePrefix = {arXiv},
    primaryClass = {astro-ph.CO}
}

@article{Kim2012,
    author = {Kim, Jaiseung and Naselsky, Pavel and Mandolesi, Nazzareno},
    title = {{HARMONIC IN-PAINTING OF COSMIC MICROWAVE BACKGROUND SKY BY CONSTRAINED GAUSSIAN REALIZATION}},
    journal = {Astrophys. J. Lett.},
    volume = {750},
    number = {1},
    pages = {L9},
    year = {2012},
    doi = {10.1088/2041-8205/750/1/L9},
    eprint = {1202.0188},
    archivePrefix = {arXiv},
    primaryClass = {astro-ph.CO}
}

@article{Gruetjen2017,
    author = {Gruetjen, H. F. and Fergusson, J. R. and Liguori, M. and Shellard, E. P. S.},
    title = {{Using inpainting to construct accurate cut-sky CMB estimators}},
    journal = {Phys. Rev. D},
    volume = {95},
    number = {4},
    pages = {043532},
    year = {2017},
    doi = {10.1103/PhysRevD.95.043532},
    eprint = {1510.03103},
    archivePrefix = {arXiv},
    primaryClass = {astro-ph.CO}
}

@article{Andrews2023,
    author = {Andrews, Adam and Jasche, Jens and Lavaux, Guilhem and Schmidt, Fabian},
    title = {{Bayesian field-level inference of primordial non-Gaussianity using next-generation galaxy surveys}},
    journal = {Mon. Not. Roy. Astron. Soc.},
    volume = {520},
    number = {4},
    pages = {5746--5763},
    year = {2023},
    doi = {10.1093/mnras/stad432},
    eprint = {2203.08838},
    archivePrefix = {arXiv},
    primaryClass = {astro-ph.CO}
}

@article{Schmidt2019,
    author = {Schmidt, Fabian and Elsner, Franz and Jasche, Jens and Nguyen, Nhat Minh and Lavaux, Guilhem},
    title = {{A rigorous EFT-based forward model for large-scale structure}},
    journal = {JCAP},
    volume = {2019},
    number = {01},
    pages = {042},
    year = {2019},
    doi = {10.1088/1475-7516/2019/01/042},
    eprint = {1808.02002},
    archivePrefix = {arXiv},
    primaryClass = {astro-ph.CO}
}

@article{Nguyen2024,
    author = {Nguyen, Nhat-Minh and Schmidt, Fabian and Tucci, Beatriz and Reinecke, Martin and Kosti{\'c}, Andrija},
    title = {{How Much Information Can Be Extracted from Galaxy Clustering at the Field Level?}},
    journal = {Phys. Rev. Lett.},
    volume = {133},
    number = {22},
    pages = {221006},
    year = {2024},
    doi = {10.1103/PhysRevLett.133.221006},
    eprint = {2403.03220},
    archivePrefix = {arXiv},
    primaryClass = {astro-ph.CO}
}

@article{JascheWandelt2013,
    author = {Jasche, Jens and Wandelt, Benjamin D.},
    title = {{Bayesian physical reconstruction of initial conditions from large-scale structure surveys}},
    journal = {Mon. Not. Roy. Astron. Soc.},
    volume = {432},
    number = {2},
    pages = {894--913},
    year = {2013},
    doi = {10.1093/mnras/stt449},
    eprint = {1203.3639},
    archivePrefix = {arXiv},
    primaryClass = {astro-ph.CO}
}

@article{Millea2019,
    author = {Millea, Marius and Anderes, Ethan and Wandelt, Benjamin D.},
    title = {{Bayesian delensing of CMB temperature and polarization}},
    journal = {Phys. Rev. D},
    volume = {100},
    number = {2},
    pages = {023509},
    year = {2019},
    doi = {10.1103/PhysRevD.100.023509},
    eprint = {1708.06753},
    archivePrefix = {arXiv},
    primaryClass = {astro-ph.CO}
}

@article{Millea2021,
    author = {Millea, M. and others},
    title = {{Optimal Cosmic Microwave Background Lensing Reconstruction and Parameter Estimation with SPTpol Data}},
    journal = {Astrophys. J.},
    volume = {922},
    number = {2},
    pages = {259},
    year = {2021},
    doi = {10.3847/1538-4357/ac02bb},
    eprint = {2012.01709},
    archivePrefix = {arXiv},
    primaryClass = {astro-ph.CO}
}

@article{BeyondPlanck2023,
    author = {{BeyondPlanck Collaboration} and Andersen, K. J. and others},
    title = {{BeyondPlanck I. Global Bayesian analysis of the Planck Low Frequency Instrument data}},
    journal = {Astron. Astrophys.},
    volume = {675},
    pages = {A1},
    year = {2023},
    doi = {10.1051/0004-6361/202244953},
    eprint = {2011.05609},
    archivePrefix = {arXiv},
    primaryClass = {astro-ph.CO}
}

@article{Philcox2023,
    author = {Philcox, Oliver H. E.},
    title = {{Optimal estimation of the binned mask-free power spectrum, bispectrum, and trispectrum on the full sky: Scalar edition}},
    journal = {Phys. Rev. D},
    volume = {107},
    number = {12},
    pages = {123516},
    year = {2023},
    doi = {10.1103/PhysRevD.107.123516},
    eprint = {2303.08828},
    archivePrefix = {arXiv},
    primaryClass = {astro-ph.CO}
}

@book{MacKay2003,
    author = {David J. C. MacKay},
    title = {{Information Theory, Inference, and Learning Algorithms}},
    publisher = {Cambridge University Press},
    year = {2003},
    isbn = {9780521642989},
    address = {Cambridge}
}

@article{Slepian2024,
    author = {Slepian, Zachary},
    title = {{Algorithm to produce a density field with given two-, three-, and four-point correlation functions}},
    journal = {RAS Tech. Instrum.},
    volume = {3},
    number = {1},
    pages = {584--592},
    year = {2024},
    doi = {10.1093/rasti/rzae028},
    eprint = {2306.05383},
    archivePrefix = {arXiv},
    primaryClass = {astro-ph.CO},
    note = {[Erratum: RAS Tech.Instrum. 4, rzae067 (2025)]}
}

@article{SlepianGreco2025,
  title={Harmony of the Spheres: Extension to All Points of an Algorithm for Producing a Density Field with Given Two-, Three-, and Four-Point Correlation Functions},
  author={Slepian, Zcahary and Greco, Alessandro},
  journal={arXiv preprint arXiv:2512.18547},
  year={2025}
}
